\documentclass[ prd, twocolumn, twoside, preprintnumbers, superscriptaddress, nofootinbib, natbib, bm, amsrefs ]{revtex4-2}
\usepackage{graphicx}
\usepackage{xcolor}
\usepackage{amsmath, amstext, amsfonts,amssymb, amsthm}
\usepackage{comment}
\usepackage[utf8]{inputenc}
\renewcommand{\arraystretch}{1.3}
\usepackage{multirow}
\newcommand{\ov}{\overline}

\definecolor{BlueViolet}{rgb}{0.2, 0.00, 0.7}
\definecolor{Blue}{rgb}{0.15, 0.00, 0.9}
\definecolor{lightblue}{rgb}{0.15, 0.35, 0.95}
\definecolor{kitgreen}{rgb}{0,0.58823, 0.50980}
\usepackage[
colorlinks=true, linkcolor=lightblue,citecolor=lightblue,urlcolor=kitgreen]{hyperref} 
\newcommand{\Slash}[1]{{\ooalign{\hfil/\hfil\crcr$#1$}}}

\newcommand{\Eprint}[1]{\href{#1}}

\definecolor{lb}{rgb}{.74,.83,.9}
\definecolor{ly}{rgb}{1,.92,.8}
\definecolor{lr}{rgb}{.98,.85,.87}

\begin{document}

\preprint{KEK--TH--2891}

\title{Probing new physics with muon and missing energy plus $b$-jet at the LHC}

\author{Tatsuya Banno}
\affiliation{Department of Physics,
Nagoya University, Nagoya 464-8602, Japan}

\author{Motoi Endo}
\affiliation{KEK Theory Center, IPNS, KEK, Tsukuba 305--0801, Japan}
\affiliation{Graduate Institute for Advanced Studies, SOKENDAI, Tsukuba, Ibaraki 305--0801, Japan}

\author{Syuhei Iguro}
\affiliation{Institute for Advanced Research, Nagoya University, Nagoya 464-8601, Japan}
\affiliation{Kobayashi-Maskawa Institute for the Origin of Particles and the Universe, Nagoya University, Nagoya 464--8602, Japan}

\begin{abstract}
The charged-current transitions $b\to c\mu\overline\nu$ and $b\to u\mu\overline\nu$ provide important probes of new physics and underpin the determination of the Cabibbo-Kobayashi-Maskawa matrix elements $|V_{cb}|$ and $|V_{ub}|$.
Independent tests of these interactions are therefore essential for both new-physics searches and precision flavor studies.
We investigate high-$p_T$ muon plus missing-transverse-momentum events at the Large Hadron Collider (LHC), comparing inclusive and $b$-tagged event categories. 
Our study shows that the $b$-jet requirement strongly suppresses Standard Model backgrounds and provides sensitivities comparable to, and in some Wilson coefficients up to about $10-15\%$ stronger than, those of the inclusive analysis at the high-luminosity (HL)-LHC.
While this improvement is modest, the tagged category  probes bottom-associated production and provides complementary information on the flavor structure of a possible signal.
For a representative heavy-mediator benchmark, the expected one-sided $95\%$ confidence-level (CL) limits reach $|C_T^{c\mu}|\simeq0.042$ and $|C_T^{u\mu}|\simeq0.094$, probing parameter regions comparable to those currently accessible in low-energy flavor analyses.
Selecting positive muons improves the $b\to u$ limits by only a few percent.
The charge asymmetry of a possible signal could help distinguish $b\to u$ from $b\to c$ interactions.\\
---------------------------------------------------------------------------------------------------------------------------------
\end{abstract}

\maketitle
\section{\boldmath Introduction}
\label{sec:intro}
The charged-current transitions $b\to c\ell\ov\nu$ and $b\to u\ell\ov\nu$, with $\ell=e,\mu$, probe the Standard Model (SM) and possible new physics (NP) and underpin the determinations of the Cabibbo--Kobayashi--Maskawa (CKM) matrix elements $|V_{cb}|$ and $|V_{ub}|$~\cite{Cabibbo:1963yz,Kobayashi:1973fv}.
NP contributions could be partly absorbed into CKM elements extracted under the SM assumption, affecting the interpretation of other flavor observables, including rare kaon decays $K\to\pi\nu\ov\nu$ and $B_s$--$\ov B_s$ mixing.
Independent tests of these interactions are therefore essential for consistent precision flavor analyses.

Recent low-energy analyses illustrate that sizable NP contributions remain allowed.
Fits to semileptonic $b\to c l\ov\nu$ data, in which NP Wilson coefficients and hadronic parameters are determined simultaneously, can still allow dimensionless NP coefficients of order $0.05$--$0.1$, normalized to the corresponding SM charged-current amplitude as defined below, depending on the operator and fit assumptions \cite{Iguro:2020cpg,Carvunis:2025vab,Fang:2026hru,Bordone:2026gqs}.
Even larger coefficients can be allowed when several NP operators are included simultaneously.
In particular, the inclusive analysis of Ref.~\cite{Carvunis:2025vab} exhibits approximate flat directions arising from cancellations among different NP contributions.
These results reinforce the importance of independent tests that do not rely on the hadronic inputs used in these fits.

For $b\to u\mu\bar\nu$, the leptonic decay $B\to\mu\bar\nu$ strongly constrains scalar interactions, while vector contributions are degenerate with $|V_{ub}|$ and the tensor operator does not contribute to this two-body decay.
Differential $B\to\pi\mu\bar\nu$ measurements provide complementary information and constrain vector and tensor contributions at around the $\mathcal{O}(0.1)$ level, depending on the treatment of $|V_{ub}|$ and the fit assumptions \cite{Ray:2023xjn}.
An independent high-energy probe is therefore valuable for testing these interactions with different theoretical and experimental systematics.

Such tests are provided by high-energy searches at the LHC \cite{Dumont:2016xpj,Altmannshofer:2017poe,Iguro:2017ysu,Abdullah:2018ets,Iguro:2018fni,Greljo:2018tzh,Baker:2019sli,Fuentes-Martin:2020lea,Marzocca:2020ueu,Iguro:2020keo,Endo:2021lhi,Jaffredo:2021ymt,Iguro:2022uzz,Blanke:2022pjy,Allwicher:2022gkm,Allwicher:2022mcg,Allwicher:2024mzw}.
Through processes related by crossing symmetry, the NP interactions contributing to $b\to u_q\mu\bar\nu$, with $u_q=c,u$, can also produce events containing a high-$p_T$ muon and large missing transverse momentum.
We focus on the muon mode in this work, while a similar sensitivity is expected in the electron mode.
We denote the missing transverse-momentum vector by $\vec p_T^{\,\mathrm{miss}}$ and its magnitude by $p_T^{\mathrm{miss}}\equiv|\vec p_T^{\,\mathrm{miss}}| \equiv\Slash{E}_T$.
The high-energy tails of inclusive $\mu+\Slash{E}_T$ distributions have therefore been used to constrain these interactions.
By probing the same interactions at much higher momentum transfers, these searches complement low-energy flavor measurements and provide constraints independent of the hadronic form factors entering semileptonic $B$ decays.

A complementary search strategy is to require an additional $b$-tagged jet and consider $pp\to b\mu^\pm+\Slash{E}_T$ induced by $bu_q\mu\nu$ interactions.
The $b$-tagging requirement suppresses backgrounds involving misidentified light-flavor jets, while the direct SM charged-current contribution associated with $b\to q\mu\ov\nu$ is CKM suppressed.
Beyond background suppression, the $b$-tag requirement provides information on the quark-flavor structure of the underlying four-fermion interaction.

An inclusive $\mu+\Slash{E}_T$ search alone does not establish whether the interaction involves a bottom quark, whereas the $b$-tagged category tests its association with bottom-quark production.
The potential of this strategy has been demonstrated in searches for $\tau\nu+b$ final states, where the sensitivity to the Wilson coefficients can improve by several tens of percent relative to inclusive $\tau\nu$ searches \cite{Endo:2021lhi}.
Recent advances in machine-learning-based jet flavor tagging have further improved the rejection of charm and light-flavor jets at a fixed $b$-tagging efficiency, providing additional motivation to revisit this search strategy \cite{ATLAS:2026vyw}.
Although the collider sensitivities below are evaluated one operator at a time, they provide complementary information that is not subject to the low-energy flat directions involving multiple Wilson coefficients.

Despite the similarity of the underlying interactions, the $\mu\nu+b$ and $\tau\nu+b$ searches involve different background compositions and reconstructed kinematics. 
Backgrounds involving jets misidentified as hadronically decaying $\tau$ leptons, such as $Z(\to\nu\ov\nu)+\rm{jets}$ which is one of the contributing backgrounds, are expected to be negligible when an isolated muon is required instead. 
Moreover, the additional neutrino from the hadronic $\tau$ decay also affects the reconstructed transverse-mass distribution, which is central to searches in the high-energy tail.
Consequently, the sensitivity of the muon channel cannot be obtained by simply rescaling the $\tau\nu+b$ results.
We therefore perform a dedicated analysis of $pp\to b\mu^\pm+\Slash{E}_T$ to assess its sensitivity to NP in $b\to c\mu\ov\nu$ and $b\to u\mu\ov\nu$. 
We consider all five dimension-six semileptonic operators with left-handed neutrinos and evaluate the projected sensitivities.
In addition to extending the $\tau\nu+b$ strategy to the muon final state, the present analysis includes the $b\to u\mu\ov\nu$ transition, which was not considered in the previous $\tau\nu+b$ study of Ref.~\cite{Endo:2021lhi}.

This paper is organized as follows.
In Sec.~\ref{sec:setup}, we introduce the effective interactions and describe the signal and background simulations and event selections. 
In Sec.~\ref{sec:numerics}, we present the statistical procedure and the projected sensitivities to the Wilson coefficients and discuss their dependence on the analysis assumptions. 
Section~\ref{sec:conclusion} is devoted to our conclusions.

\begin{widetext}
\section{\boldmath Analysis setup}
\label{sec:setup}
In this section, we introduce the effective Hamiltonian for $b\to u_q\mu\bar\nu$ and its leptoquark realizations. 
We then describe the generation of the signal and background samples, the detector simulation, and the event selections defining the inclusive and $b$-tagged categories.

\subsection{\boldmath Effective Hamiltonian}
\label{sec:Int}
We introduce the weak Hamiltonian for the semileptonic transition $b \to u_q\mu\ov\nu$: 
\begin{align}
 \label{Eq:effH}
 {\mathcal H}_{\rm{eff}}=2 \sqrt 2 G_FV_{u_qb} \Bigl[ 
 & \,(1 + C_{V_L}^{u_q\mu}) (\overline{u_q} \gamma^\mu P_Lb)(\overline{\mu} \gamma_\mu P_L \nu_{\mu})  +C_{V_R}^{u_q\mu} (\overline{u_q} \gamma^\mu P_Rb)(\overline{\mu} \gamma_\mu P_L \nu_{\mu}) \nonumber \\[0.1em]
 & +C_{S_R}^{u_q\mu} (\overline{u_q} P_Rb)(\overline{\mu} P_L \nu_{\mu}) 
 +C_{S_L}^{u_q\mu} (\overline{u_q} P_Lb)(\overline{\mu} P_L \nu_{\mu})  
 +C_{T}^{u_q\mu} (\overline{u_q} \sigma^{\mu\nu}P_Lb)(\overline{\mu} \sigma_{\mu\nu} P_L \nu_{\mu}) \Bigl] + \,\text{h.c.}.
\end{align} 
\end{widetext}
Here, $u_q=u,c$ for $q=1,2$,  $\sigma^{\mu\nu}=i[\gamma^\mu,\gamma^\nu]/2$ and $P_{L/R}=(1\mp\gamma_5)/2$ are the chiral projectors.
We consider only left-handed neutrinos.
The dimensionless Wilson coefficients (WCs) $C_X^{u_q\mu}$, with $X=V_L,V_R,S_L,S_R,T$, parameterize NP contributions normalized to $2\sqrt{2}G_F V_{u_qb}$.
In this work, we take $|V_{cb}| = 0.0419$ and $|V_{ub}| = 0.00376$ from the Particle Data Group (PDG)~\cite{PDG26}.

Throughout this work, the WCs are evaluated at the fixed reference scale $\mu_{\rm{LHC}}=1\,\rm{TeV}$, representative of the characteristic energy scale of the high-$p_T$ events considered in our analysis.
For example, integrating out a heavy mediator can generate WCs of the form
\begin{align} 
\label{eq:WCEFT}
2\sqrt{2}G_F V_{u_qb} C_X^{u_q\mu}(\Lambda_{\rm{NP}}) =N_X\frac{h_1h_2}{m_{\rm{NP}}^2}\,,
\end{align}
where $m_{\rm{NP}}$ is the mediator mass and $h_{1,2}$ are its couplings to SM fermions.
The numerical factor $N_X$ depends on the mediator and the Lorentz structure of the effective operator.
Here, we neglect renormalization-group evolution (RGE) between the mediator mass scale and $\mu_{\rm{LHC}}$.\footnote{
Including three-loop QCD and one-loop QED running, the Wilson coefficients evolve approximately as $C_{S_{L/R}}(\mu_b)\simeq 1.71\,C_{S_{L/R}}(\mu_{\rm LHC})$ and $C_T(\mu_b)\simeq 0.84\,C_T(\mu_{\rm LHC})$~\cite{Alonso:2013hga,Gonzalez-Alonso:2017iyc}.
}
We employ scalar and vector leptoquarks (LQs) as explicit $t$-channel realizations of the effective interactions, following Ref.~\cite{Iguro:2020keo}.
Keeping the full mediator propagators allows us to assess finite-mass effects beyond the contact-interaction approximation.
Details of the LQ interactions and the corresponding Wilson coefficients are collected in Appendix~\ref{app:EFT_LQ}.

\subsection{\boldmath Event generation}
\label{sec:EG}
We compare two event selections: an inclusive $\mu+\Slash{E}_T$ selection and a $b$-tagged selection.
The inclusive selection imposes neither a jet multiplicity requirement nor a flavor-tagging requirement.
The $b$-tagged selection instead requires exactly one $b$-tagged jet and a total of one to three accepted jets.
Thus, the inclusive selection is not a $b$-jet-veto category, and the two selections are not mutually exclusive.
We evaluate the projected sensitivities for integrated luminosities of $139\,\rm{fb}^{-1}$, $500\,\rm{fb}^{-1}$, and $3\,\rm{ab}^{-1}$.

We simulate proton--proton collisions at a center-of-mass energy of $\sqrt{s}=13\,\rm{TeV}$.
Parton-level events are generated with {\tt MadGraph5\_aMC@NLO} (MG5) version 3.6.4~\cite{Alwall:2014hca}, using the {\tt NNPDF2.3} leading-order parton distribution functions (PDFs)~\cite{Ball:2012cx}.
Parton showering and hadronization are performed with {\tt PYTHIA8}~\cite{Bierlich:2022pfr}, followed by fast detector simulation with {\tt DELPHES3}~\cite{deFavereau:2013fsa}.
Samples with different matrix-element parton multiplicities are combined using $k_T$-MLM matching, with $\texttt{xqcut}=30\,\rm{GeV}$ and $\texttt{qCut}=45\,\rm{GeV}$.
The renormalization and factorization scales are chosen dynamically by the event generator, independently of the reference scale.

The simulated SM backgrounds comprise $W+\rm{jets}$, $t\bar t$, associated $tW$ production, electroweak $\mu\nu+\rm{jets}$ production, and $Z/\gamma^*\to\tau^+\tau^-+\rm{jets}$.
Our background model differs from that of the $\tau_h\nu+b$ analysis of Ref.~\cite{Endo:2021lhi} in both the decay channels and the simulated processes, where $\tau_h$ denotes a hadronically decaying tau lepton.
We treat prompt muons and muons from $\tau\to\mu\nu\overline\nu$ separately in the $W+\mathrm{jets}$ and $t\overline t$ samples.
We neglect nonprompt or misidentified muons, diboson events with a lost charged lepton, single-top channels other than $tW$, and $Z/\gamma^*\to\mu^+\mu^-+\mathrm{jets}$ events with one lost muon, which were subleading in Ref.~\cite{Endo:2021lhi}.

The agreement of our charge-inclusive yields with the ATLAS expectations in the high-$m_T$ region \cite{ATLAS:2019lsy}, discussed in Appendix~\ref{app:cutflow}, provides an inclusive normalization cross-check, but does not necessarily validate their extrapolation to the $b$-tagged category.
A complete treatment would require data-driven background estimates in a dedicated experimental analysis.

The $W+\rm{jets}$ background is separated into direct $W\to\mu\nu$ production and $W\to\tau\nu$ production followed by a muonic $\tau$ decay.
Both muon charges are included, and the samples contain up to two additional partons (jets) at the matrix-element level.
We generate approximately $1\times10^7$ and $2\times10^6$ events for the direct-muon and tau-mediated samples, respectively.
The SM charged-current contributions involving the same $b\to c,u$ flavor transitions as the signal are suppressed by $|V_{cb}|^2$ and $|V_{ub}|^2$ and are small in the selected high-$m_T$ region \cite{Endo:2021lhi}.

The $t\bar t$ background is divided into five categories according to the decays of the two $W$ bosons: $(\mu\nu,jj)$, $(\tau\nu,jj)$, $(\mu\nu,\tau\nu)$, $(\mu\nu,\mu\nu)$, and $(\tau\nu,\tau\nu)$.
Here, $jj$ denotes a hadronic $W$ decay, and the corresponding charge-conjugate configurations are included.
For these categories, we generate approximately $1\times10^7$, $4\times10^6$, $4\times10^6$, $1\times10^7$, and $6\times10^6$ events, respectively.
The generated processes contain up to one additional parton in the production process or the top decays.
The two partons from a hadronic $W$ decay are not counted as additional radiation.
The tau-containing samples account for muons originating from tau decays, while the mixed $(\mu\nu,\tau\nu)$ category also contains a direct muon.
These categories are defined by the generated decay chains, so events with two generated muons can enter the single-muon selection if only one passes the reconstruction and acceptance requirements.

For associated $tW$ production, we include both $tW^-$ and $\bar tW^+$, requiring one $W$ to decay directly to $\mu\nu$ and the other hadronically.
The muonic decay can originate from either the top-decay $W$ or the associated $W$.
We include zero or one additional production-level parton and generate $5\times10^6$ events.
This sample does not include dileptonic $tW$ decays or tau-mediated muons.

The vector-boson-pair background, denoted by $VV$, is simulated through the electroweak processes $pp\to\mu^\pm\nu+jj$ and $pp\to\mu^\pm\nu+jjj$, with the appropriate neutrino or antineutrino for each muon charge.
We generate $5\times10^6$ events.
In particular, a complete simulation of the $WW$, $WZ/\gamma^*$, and $ZZ/\gamma^*$ backgrounds is not considered since they are subleading \cite{Endo:2021lhi}.

For $Z/\gamma^*\to\tau^+\tau^-+\mathrm{jets}$, we include up to two additional matrix-element partons and generate $6\times10^6$ events.
Tau decays are handled by {\tt PYTHIA8}.
This sample is distinct from the omitted $Z\to\nu\overline\nu+\mathrm{jets}$ background, which requires a misidentified charged-lepton candidate.

The quoted event counts refer to the MG5 samples before shower matching.
Expected yields are normalized using the matched cross sections, integrated luminosity, relevant branching fractions, and selection efficiencies.

\begin{figure*}[t] 
\centering \includegraphics[width=0.47\textwidth]{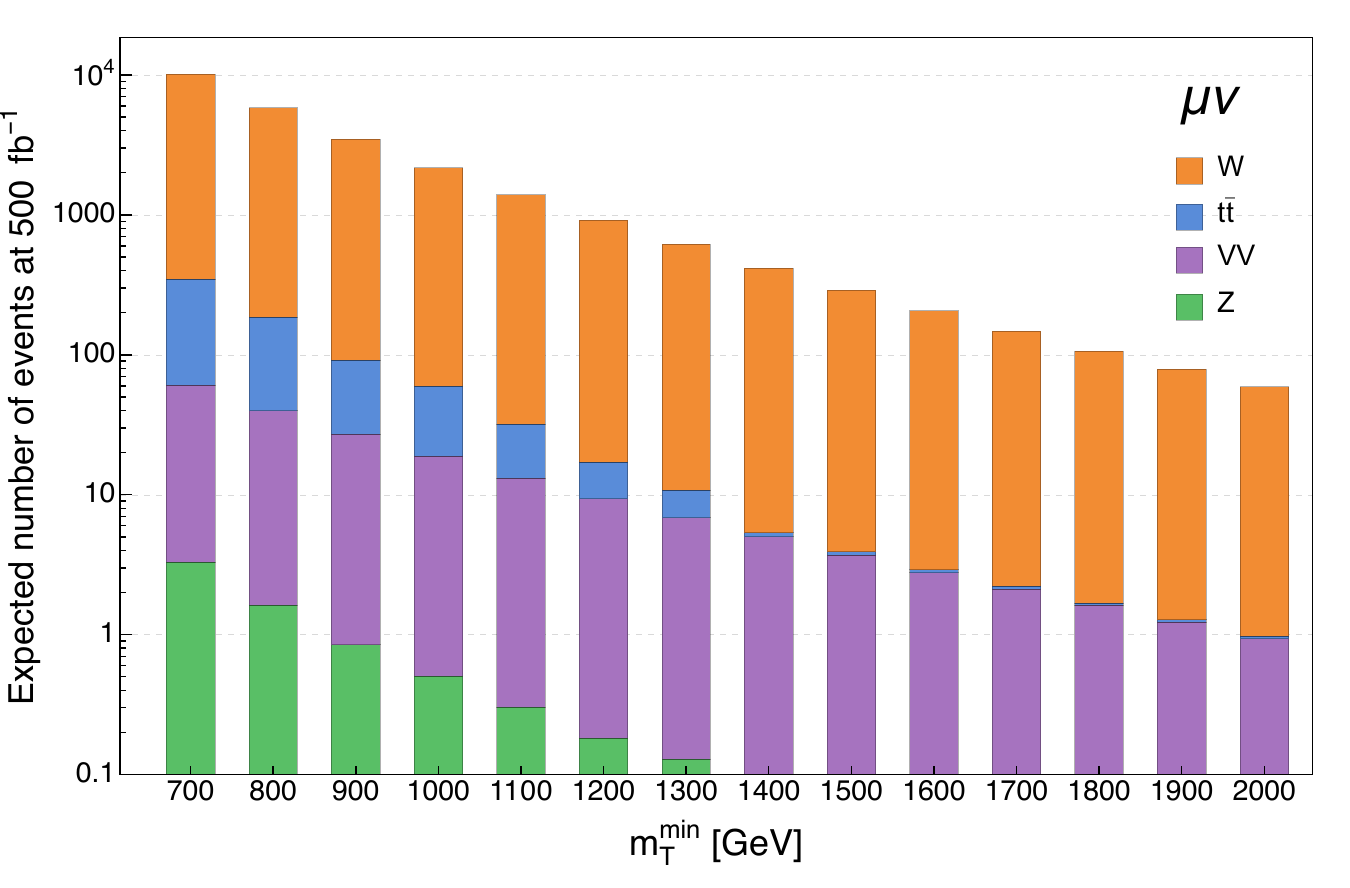}
\hfill
\includegraphics[width=0.47\textwidth]{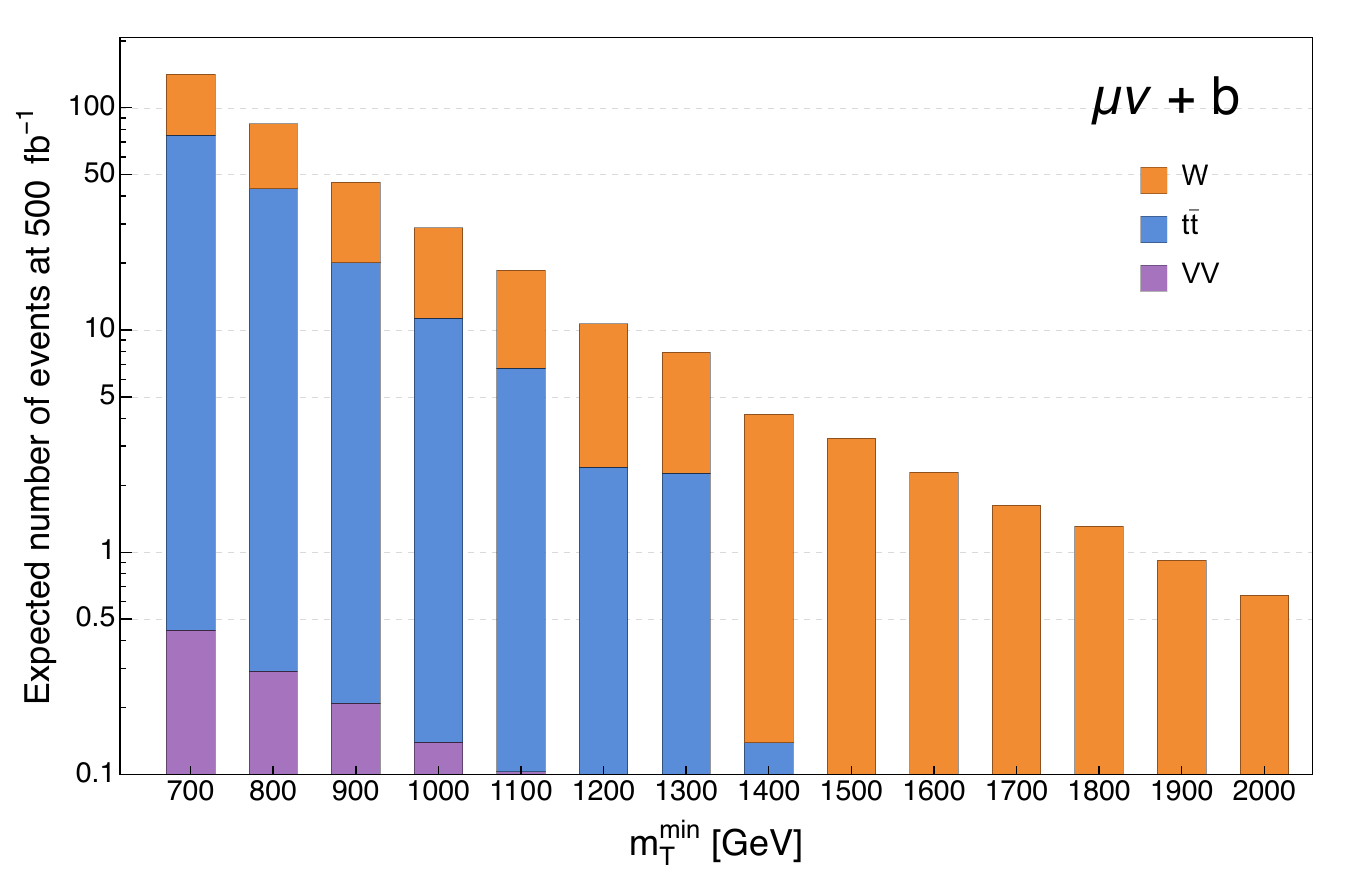}
\caption{
Expected background yields for the inclusive selection (left) and the $b$-tagged selection (right) at $\sqrt{s}=13\,\rm{TeV}$ and an integrated luminosity of $500\,\rm{fb}^{-1}$.
Each bar represents the cumulative yield for $m_T>m_T^{\min}$, with the background categories stacked as indicated in the legends.
Further sub-dominant background contributions are not shown.
}
\label{fig:BGcomposition}
\end{figure*}

Signal samples are generated separately for the $b\to c\mu\overline\nu$ and $b\to u\mu\overline\nu$ interactions, with $5\times10^5$ parton-level events for each operator benchmark.
Both muon charges are included, and SM $W$-exchange diagrams are excluded.
We retain only the nonresonant $t$-channel mediator-exchange contribution; on-shell single and pair production of the leptoquarks is not included. 
The mediator-mass dependence studied below therefore arises from the momentum dependence of the off-shell propagator rather than from resonant production.
Interference between the SM and $V_L$ amplitudes is suppressed relative to the NP-squared contribution in the high-energy tail.
The SM amplitude scales as $g^2/\hat{s}$ because of the off-shell $W$ propagator, whereas the contact-interaction amplitude scales as $G_F C_{V_L}^{u_q\mu}$.
Here, $\hat{s}$ denotes the squared partonic center-of-mass energy.
Consequently, the interference contribution relative to the NP-squared contribution decreases approximately as $g^2/(\hat{s} G_F|C_{V_L}^{u_q\mu}|)$.
We neglect this contribution in the analysis.\footnote{ 
The suppression becomes less effective for smaller Wilson coefficients or lower momentum transfers.
The SM--NP interference should therefore be retained in a precision analysis once the sensitivity approaches the percent level; see Ref.~\cite{Fuentes-Martin:2020lea}.
}
We use $m_{\rm NP}=10\,\mathrm{TeV}$ as a heavy-mediator reference and vary the mediator mass to quantify finite-propagator effects and the approach to the contact-interaction limit.

We next describe the event selections applied to the simulated samples.
To improve the generation efficiency in the high-energy region of interest, we impose sample-dependent generation-level preselection requirements.
For samples containing a prompt muon at the matrix-element level, we generally require $p_{T,\mu}>200\,\mathrm{GeV}$, together with $p_T^{\mathrm{miss}}>200\,\mathrm{GeV}$ for most such samples.
For tau-mediated samples, the corresponding transverse-momentum requirement is applied to the parent tau rather than to the muon from its subsequent decay, and no common generation-level requirement on $p_T^{\mathrm{miss}}$ is imposed.
Dilepton and semileptonic top-quark samples use additional topology-dependent requirements on the individual charged leptons or hard matrix-element partons.
Matrix-element partons otherwise satisfy $p_{T,j}>20\,\mathrm{GeV}$, with a loose generation-level acceptance of $|\eta_\ell|,|\eta_j|<5$.
These generation-level requirements are distinct from the common reconstruction-level selection described below.

After detector simulation, reconstructed electrons, muons and jets are accepted if they satisfy $|\eta_e|<2.5$ and $p_{T,e}>20\,\mathrm{GeV}$, $|\eta_\mu|<2.1$ and $p_{T,\mu}>70\,\mathrm{GeV}$, and $|\eta_j|<2.5$ and $p_{T,j}>20\,\mathrm{GeV}$.
We require exactly one accepted muon and veto events containing an accepted electron.
We require the missing transverse momentum to satisfy $\Slash{E}_T>150\,\mathrm{GeV}$ and impose $0.7 < p_{T,\mu}/{\Slash{E}_T} < 1.3$ and $\left| \Delta\phi\bigl(\mu,\vec p_T^{\,\mathrm{miss}}\bigr) \right| > 2.4$.
These requirements select an approximately back-to-back configuration of the muon and the missing transverse momentum.
For the $b$-tagged category, we require one to three accepted jets, exactly one of which is $b$ tagged.
The inclusive category imposes neither the jet-multiplicity nor the flavor-tagging requirement.
We denote by $\epsilon_{i\to j}$ the probability that a jet of true flavor $i$ is identified as a jet of flavor $j$.
We implement flavor tagging through event weights, using tagging probabilities of $\epsilon_{b\to b}=0.60$, $\epsilon_{c\to b}=1/426$, and $\epsilon_{j\to b}=1/14700$ for bottom, charm, and light-flavor jets, respectively \cite{ATLAS:2026vyw}.
At the same $b$-tagging efficiency, this working point provides approximately $16$ and $11$ times stronger rejection of charm and light-flavor jets, respectively compared to the previous work \cite{Endo:2021lhi}.\footnote{
The CMS Unified Particle Transformer version 2 is expected to provide further improvements in jet-flavor separation~\cite{CMS-DP-2025-081}.
Adopting this flavor-tagging could improve the sensitivity further.
}
Finally, we evaluate the sensitivity for lower thresholds on the transverse mass,
\begin{align}
m_T =\sqrt{2p_{T,\mu}\Slash{E}_T \left[1-\cos\Delta\phi\bigl(\mu,\vec p_T^{\,\rm{miss}}\bigr)\right]},
\end{align}
ranging from $700$ to $2000\,\rm{GeV}$ in steps of $100\,\rm{GeV}$.

\section{\boldmath Numerical analysis} 
\label{sec:numerics} 
We first examine the simulated event yields and background distributions for the inclusive and $b$-tagged selections.
We then present the projected sensitivities to the five semileptonic Wilson coefficients and discuss the impact of muon-charge selection, the optimization of the transverse-mass threshold, and finite-mediator-mass effects.

\subsection{Event yields and distributions} 
\label{sec:yields} 
Figure~\ref{fig:BGcomposition} compares the expected background yields for the inclusive and $b$-tagged selections at an integrated luminosity of $500\,\rm{fb}^{-1}$.
Each bin represents the cumulative number of events above the indicated lower transverse-mass threshold, $m_T>m_T^{\min}$. 
The complete background and signal cut flows, including results for the positive-muon selection, are provided in Appendix~\ref{app:cutflow}.

For the inclusive selection, the background is dominated by $W+\rm{jets}$ over the full range of $m_T^{\min}$ considered. 
The $t\bar t$ contribution is sizable at relatively low thresholds but decreases more rapidly as $m_T^{\min}$ is increased.
The electroweak $\mu\nu+\rm{jets}$ and $Z/\gamma^*\to\tau^+\tau^-+\rm{jets}$ contributions remain subleading after the high-$p_T$ selections.
Muons originating from tau decays are included in the corresponding process categories and provide only a small correction to the direct-muon contributions in the signal region.

The $b$-tagged selection substantially reduces the total background.
At $m_T^{\min}=700\,\rm{GeV}$, the inclusive selection contains approximately $1.0\times10^4$ background events, whereas approximately $141$ events remain after the $b$-tagged selection.
At this threshold, the tagged background receives comparable contributions from $t\bar t$ and $W+\rm{jets}$.
As $m_T^{\min}$ is increased, the $t\bar t$ component decreases rapidly and $W+\rm{jets}$ becomes the dominant background.
For example, at $m_T^{\min}=1\,\rm{TeV}$, the total background yields are approximately $2.2\times10^3$ and $29$ events for the inclusive and $b$-tagged selections, respectively.
The substantial background reduction allows the $b$-tagged selection to remain competitive at relatively low values of $m_T^{\min}$, where a larger fraction of the signal is retained.
At higher thresholds, however, the expected tagged-background yields become small and the sensitivity is increasingly limited by event statistics.
The optimal value of $m_T^{\min}$ is therefore determined by the competition between background suppression and signal loss, as discussed below.
Background components not displayed separately in Fig.~\ref{fig:BGcomposition} are nevertheless included in the total background yields used in the sensitivity analysis. 
This substantial background reduction motivates a direct comparison of the projected Wilson-coefficient sensitivities in the inclusive and $b$-tagged event categories.

\begin{table*}[t]
\centering
\setlength{\tabcolsep}{4.5pt}
\renewcommand{\arraystretch}{1.15}
\begin{tabular}{c c c c c c c c}
\hline\hline
Transition & $\mathcal{L}$ [$\rm{fb}^{-1}$] & Selection & $|C_{V_L}^{u_q\mu}|$ & $|C_{V_R}^{u_q\mu}|$ & $|C_{S_L}^{u_q\mu}|$ & $|C_{S_R}^{u_q\mu}|$ & $|C_T^{u_q\mu}|$ \\[2pt] \hline 
\multirow{6}{*}{$b\to c$} & \multirow{2}{*}{$139$} & inclusive & 0.16 & 0.17 & 0.19 & 0.19 & 0.10 \\ 
& & $b$-tagged & 0.18 & 0.17 & 0.20 & 0.19 & 0.098 \\ 
& \multirow{2}{*}{$500$} & inclusive & 0.12 & 0.12 & 0.13 & 0.13 & 0.075 \\
& & $b$-tagged & 0.12 & 0.12 & 0.14 & 0.13 & 0.069 \\
& \multirow{2}{*}{$3000$} & inclusive & 0.074 & 0.077 & 0.085 & 0.084 & 0.048 \\
& & $b$-tagged & 0.076 & 0.072 & 0.081 & 0.080 & 0.042 \\ \hline 
\multirow{6}{*}{$b\to u$} & \multirow{2}{*}{$139$} & inclusive & 0.37 & 0.40 & 0.44 & 0.43 & 0.25 \\
& & $b$-tagged & 0.43 & 0.42 & 0.47 & 0.47 & 0.24 \\
& \multirow{2}{*}{$500$} & inclusive & 0.27 & 0.28 & 0.31 & 0.30 & 0.18 \\
& & $b$-tagged & 0.28 & 0.27 & 0.31 & 0.31 & 0.16 \\
& \multirow{2}{*}{$3000$} & inclusive & 0.17 & 0.18 & 0.19 & 0.19 & 0.11 \\
& & $b$-tagged & 0.16 & 0.16 & 0.17 & 0.17 & 0.094 \\ \hline\hline 
\end{tabular} 
\caption{ 
Expected one-sided $95\%$ CL upper limits on the Wilson coefficients for the $10\,\rm{TeV}$ mediator benchmark using the charge-inclusive event sample. 
For each transition, operator, luminosity, and event category, $m_T^{\min}$ is optimized independently over $700$--$2000\,\rm{GeV}$. 
The limits are obtained using the exact Asimov prescription described in the text. 
}
\label{tab:WC_heavy_mediator}
\end{table*}

\subsection{New physics sensitivities} 
\label{sec:EFTresults} 
We estimate the expected exclusion sensitivities using the exact Asimov prescription for a single-bin counting experiment \cite{Bhattiprolu:2020mwi}.
For assumed signal and background yields $S_{\rm eff}$ and $B_{\rm eff}$, respectively, we define the background-only Asimov exclusion probability as
\begin{align}
p_{\rm excl}^{A}(S_{\rm eff},B_{\rm eff}) = Q\left( B_{\rm eff}+1,\, S_{\rm eff}+B_{\rm eff} \right), 
\label{eq:exact_asimov}
\end{align}
where $Q(a,x)=\Gamma(a,x)/\Gamma(a)$ is the regularized upper incomplete gamma function.
The expected one-sided $95\%$ CL upper limit is obtained by solving $p_{\rm excl}^{A}(S_{\rm eff},B_{\rm eff})=0.05$. 
For integer event counts, Eq.~\eqref{eq:exact_asimov} corresponds to the relevant cumulative Poisson probability.
This prescription remains well behaved in the low-background regime relevant to the high-$m_T$ bins of the $b$-tagged selection, while approaching the usual asymptotic behavior for large event yields.
Here, $S$ and $B$ denote the nominal signal and background yields.
For the simplified treatment of systematic uncertainties described below, they are replaced by the effective yields
\begin{align}
S_{\rm eff} &= \left(1-\delta_{\rm sys}^{\rm NP,\,u_q}\right)S, \,\,\,\, B_{\rm eff} &= \left(1+\delta_{\rm sys}^{\rm BG,\,u_q}\right)B.
\label{eq:effective_yields}
\end{align}
This prescription corresponds to a simultaneous downward variation of the signal yield and upward variation of the background yield.

To estimate the impact of systematic uncertainties, we assign fractional uncertainties of $3\%$ each to muon identification and muon-momentum reconstruction, together with a $2\%$ luminosity uncertainty.
We estimate PDF uncertainties at the representative partonic scale $\sqrt{\hat s}=1\,\mathrm{TeV}$, characteristic of the selected high-$m_T$ events.
Using {\tt NNPDF40\_nnlo\_as\_01180}, we obtain uncertainties of approximately $8\%$, $1\%$, $3\%$, $7\%$, $2\%$, and $3\%$ for the $b\bar c$, $\bar b u$, $b\bar u$, $gc$, $gu$, and $g\bar u$ initial states, respectively~\cite{NNPDF:2021njg}.
Repeating the estimate at $\sqrt{\hat s}=1.5\,\mathrm{TeV}$ does not change the result significantly.
We also include systematic uncertainties associated with flavor tagging, following Ref.~\cite{ATLAS:2024tnr}. We assign a relative uncertainty of $5\%$ to the $b$-tagging efficiency and a relative uncertainty of $20\%$ to the charm- and light-jet mistag probability.
For each transition, we define the total fractional systematic uncertainty by $(\delta_{\rm sys}^{i,\,u_q})^2 = \sum_k (\delta_k^{i,\,u_q})^2$, where $i=$ NP or BG, and the sum includes the muon-identification, momentum-reconstruction, luminosity, PDF, and, for the tagged category, flavor-tagging uncertainties specified above.

We evaluate the exclusion probability in Eq.~\eqref{eq:exact_asimov} using the shifted yields in Eq.~\eqref{eq:effective_yields}.
At fixed $m_T^{\min}$ and for large $B$, the signal yield required for exclusion scales as $\sqrt{B_{\rm eff}}$. 
Since the signal yield is proportional to $|C_X^{u_q\mu}|^2$, fixed fractional shifts in the signal and background yields change the coefficient limit by a factor that is independent of $B$ to leading order.
We use the exact Asimov prescription throughout the scan and optimize $m_T^{\min}$ separately for each quark transition, operator, integrated luminosity, and event category.
The optimization is performed over $700\,\rm{GeV}\leq m_T^{\min}\leq2000\,\rm{GeV}$ in steps of $100\,\rm{GeV}$.

Table~\ref{tab:WC_heavy_mediator} summarizes the resulting charge-inclusive limits for the $10\,\rm{TeV}$ mediator benchmark.
The projected sensitivities improve substantially with increasing integrated luminosity. 
For the $b$-tagged selection at $3\,\rm{ab}^{-1}$, the expected limits reach 
\begin{align}
|C_{V_R}^{c\mu}| \simeq 0.072, \,\,\,\,\, |C_T^{c\mu}| \simeq 0.042
\end{align}
for the $b\to c$ transition.
The corresponding sensitivities for the $b\to u$ transition are
\begin{align}
|C_{V_R}^{u\mu}| \simeq 0.16, \,\,\,\,\, |C_T^{u\mu}| \simeq 0.094. 
\end{align}
The tensor interaction is constrained more strongly than the vector and scalar interactions because it produces a larger signal yield for a fixed value of the Wilson coefficient in our normalization.

The benefit of the $b$-tagged selection becomes more pronounced as the integrated luminosity increases.
At $139\,\mathrm{fb}^{-1}$, only the tensor benchmarks benefit from the tagging requirement.
For the other operators the tagged limits are comparable to or weaker than the inclusive limits, by up to roughly 15\%.
At $500\,\mathrm{fb}^{-1}$ the relative performance depends on the operator.
At $3\,\mathrm{ab}^{-1}$ the tagged selection improves
the limits for all benchmarks except $C_{V_L}^{c\mu}$, with gains of roughly 10--15\% for $C_T^{c\mu}$, $C_{V_R}^{u\mu}$, and $C_T^{u\mu}$.
The relative advantage is generally larger in the $b\to u$ channel than in the $b\to c$ channel at $3\,\rm{ab}^{-1}$.
The detailed optimization of $m_T^{\min}$ is discussed below.

\begin{figure*}[t]
\centering 
\includegraphics[width=0.4\textwidth]{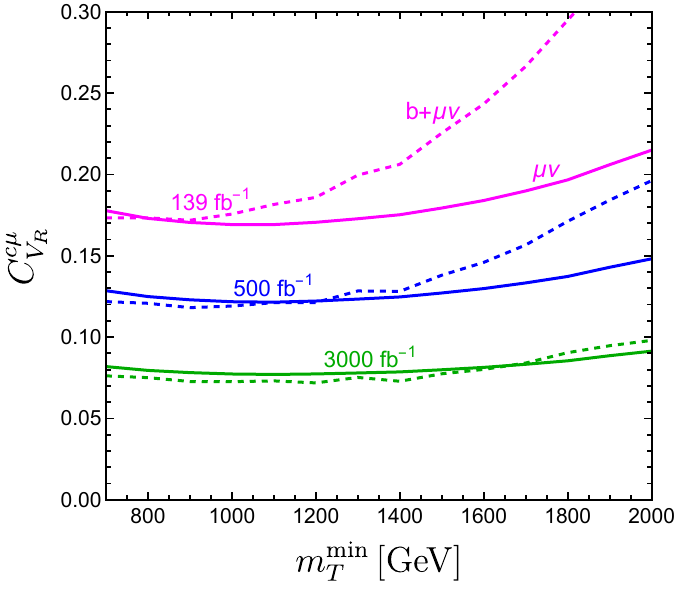}
~~~~~~\includegraphics[width=0.395\textwidth]{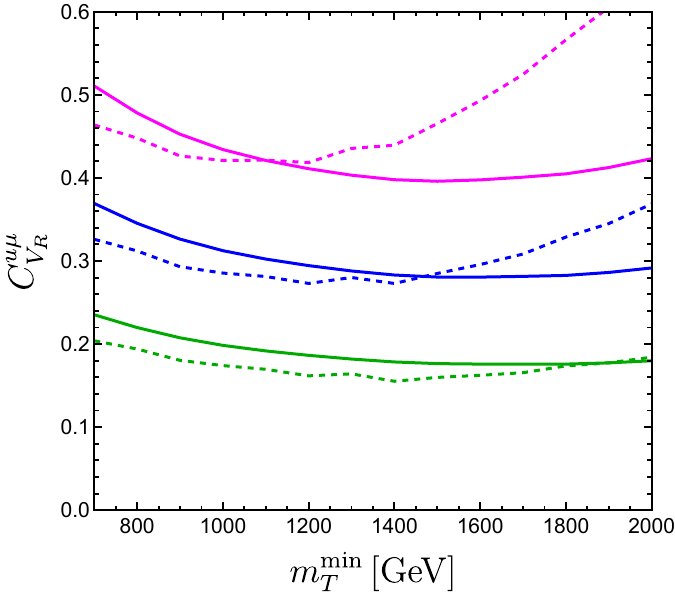} 
\caption{ 
Expected one-sided 95\% CL upper limits on $|C_{V_R}^{c\mu}|$ (left) and $|C_{V_R}^{u\mu}|$ (right) as functions of the lower transverse-mass threshold $m_T^{\min}$.
The magenta, blue, and green curves correspond to integrated luminosities of $139$, $500$, and $3000\,\rm{fb}^{-1}$, respectively.
The solid and dashed curves represent the inclusive and $b$-tagged selections, respectively.
The minima of the curves determine the optimized values of $m_T^{\min}$ used in the sensitivity analysis. } \label{fig:CVR_mTmin_dependence}
\vspace{-7pt}
\end{figure*}

A direct comparison of the numerical limits between the $b\to c$ and $b\to u$ transitions requires some care.
The Wilson coefficients are normalized by the corresponding CKM elements, while the collider rates also depend on the distinct charm- and up-quark parton luminosities.
The relative sensitivities therefore reflect an interplay between the Wilson-coefficient normalization and the parton distributions and cannot be attributed to either effect alone.

The projected HL-LHC sensitivity is also relevant to the $|V_{cb}|$ determination.
In the fits of Ref.~\cite{Fang:2026hru}, a tensor coefficient around $C_T^{c\mu}\simeq\pm0.05$ reduces the discrepancy between the exclusive and inclusive values of $|V_{cb}|$, while remaining consistent with the SM point within the current uncertainties.
The HL-LHC reach shown in Table~\ref{tab:WC_heavy_mediator} covers this region and thus would provide an independent high-energy test of this possibility. 

The relative benefit of the $b$-tagged selection is less pronounced than in the $\tau\nu+b$ analysis of Ref.~\cite{Endo:2021lhi}, where a clearer advantage was already obtained at Run-2 luminosity.
In the hadronic-tau channel, the sizable uncertainties associated with tau identification and jet-to-tau misidentification particularly penalize the inclusive selection.
No comparable lepton-identification uncertainty is present in the muon channel, allowing the inclusive $\mu\nu$ selection to remain more competitive.
This difference may explain why the advantage of the $b$-tagged category becomes more apparent at higher luminosity in the present analysis.
A direct quantitative comparison is nevertheless limited by differences in the reconstructed final states, background compositions, event selections, flavor-tagging performance, PDF inputs, and statistical treatments.

The origin of the improvement obtained with the $b$-tagged selection can be understood more directly from the dependence of the projected limits on the transverse-mass threshold.
Figure~\ref{fig:CVR_mTmin_dependence} shows this dependence for $C_{V_R}^{c\mu}$ and $C_{V_R}^{u\mu}$ as representative examples.

For each luminosity and event category, raising $m_T^{\min}$ initially improves the limit through background suppression but eventually weakens it through signal loss.
This competition produces a broad minimum, so the optimized limits are stable against moderate threshold variations.
The stronger background rejection in the tagged category often favors lower thresholds, although the optimum depends on the transition, operator, luminosity, and event category.
This interplay explains why the benefit of $b$ tagging becomes more pronounced at higher luminosity.

The additional operator benchmarks shown in Appendix \ref{app:AF} (Fig.~\ref{fig:CSRCT_mTmin_dependence}) exhibit the same general competition between background suppression and signal loss.
The tensor interaction, however, shows a somewhat different dependence on $m_T^{\min}$ from the vector and scalar scenarios.
This behavior can be traced to the distinct angular structure of the tensor interaction, which modifies the signal acceptance and shifts the preferred transverse-mass threshold relative to the other operators~\cite{Iguro:2020keo}.
Since SM--NP interference is neglected in the present analysis, the signal yield is proportional to $|C_X^{u_q\mu}|^2$.
The resulting limits are therefore insensitive to the sign or complex phase of a single nonzero Wilson coefficient.

We next examine whether additional information can be obtained by separating the event samples according to the muon charge.
To quantify the impact of the charge selection, we define
\begin{align}
R_\pm \equiv \frac{C_{\mu^\pm}^{95\%}}{C_{\rm incl}^{95\%}}, 
\end{align}
where $C_{\rm incl}^{95\%}$ and $C_{\mu^\pm}^{95\%}$ denote the expected one-sided $95\%$ CL limits obtained from the charge-inclusive and charge-selected samples, respectively.
Values of $R_\pm$ below unity indicate an improvement relative to the charge-inclusive analysis, whereas values above unity indicate a weaker expected constraint.
Table~\ref{tab:chargeID_impact} summarizes these ratios for the $10\,\rm{TeV}$ mediator benchmark at the HL-LHC.

\begin{table}[b]
\centering
\setlength{\tabcolsep}{5pt}
\renewcommand{\arraystretch}{1.15}
\begin{tabular}{lccccc}
\hline\hline
Transition & $C_{V_L}^{u_q\mu}$& $C_{V_R}^{u_q\mu}$ & $C_{S_L}^{u_q\mu}$& $C_{S_R}^{u_q\mu}$ & $C_T^{u_q\mu}$ \\[2pt] \hline
\multicolumn{6}{c}{$R_+$} \\ \hline $b\to c$ & 1.25 & 1.26 & 1.27 & 1.27 & 1.26 \\ $b\to u$ & 0.96 & 0.96 & 0.97 & 0.97 & 0.95 \\\hline\hline 
\multicolumn{6}{c}{$R_-$} \\ \hline $b\to c$ & 1.05 & 1.05 & 1.03 & 1.04 & 1.09 \\ $b\to u$ & 3.74 & 3.73 & 3.72 & 3.71 & 3.75 \\ \hline\hline 
\end{tabular}
\caption{
Impact of muon-charge selection on the sensitivity for the $10\,\rm{TeV}$ mediator benchmark at $3\,\rm{ab}^{-1}$.
The ratios $R_\pm$ compare the expected $95\%$ CL limits obtained from the charge-selected and charge-inclusive samples using the $b$-tagged event selection. 
The transverse-mass threshold is optimized independently for each charge category.
}
\label{tab:chargeID_impact}
\vspace{-7pt}
\end{table}

\begin{figure*}[t] 
\centering
\includegraphics[width=0.4\textwidth]{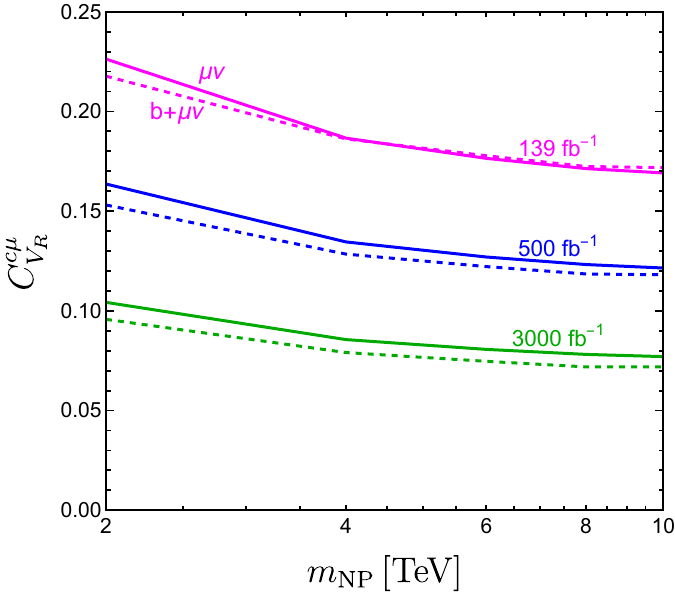}~~~~~~~ 
\includegraphics[width=0.395\textwidth]{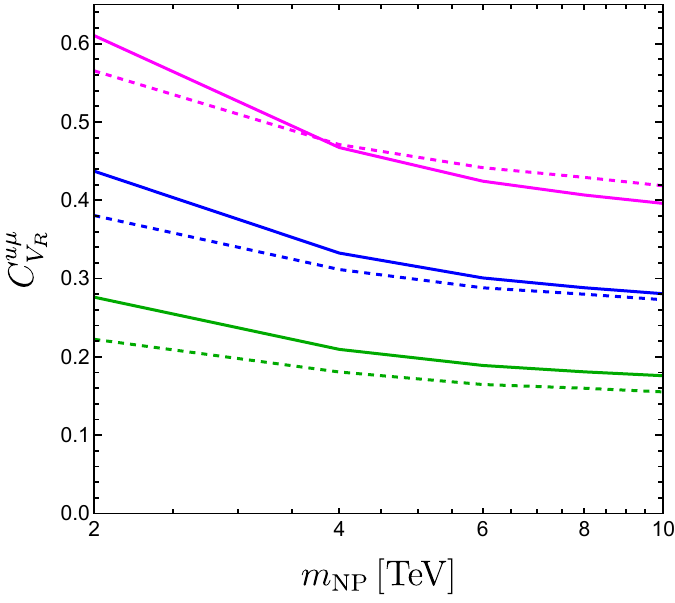} 
\caption{ 
Mediator-mass dependence of the expected one-sided 95\% CL upper limits on $|C_{V_R}^{c\mu}|$ (left) and $|C_{V_R}^{u\mu}|$ (right) at $\sqrt{s}=13\,\rm{TeV}$.
The magenta, blue, and green curves correspond to integrated luminosities of $139$, $500$, and $3000\,\rm{fb}^{-1}$, respectively.
Solid and dashed curves show the charge-inclusive selections without and with the $b$-tag requirement, respectively. 
For each mediator mass, luminosity, and event category, the lower transverse-mass threshold $m_T^{\min}$ is optimized independently.
} 
\label{fig:CVR_mass_dependence} 
\vspace{-7pt}
\end{figure*}

For $b\to c$, the negative-muon selection remains close to the charge-inclusive sensitivity, $R_-=1.03$--$1.09$, whereas the positive-muon selection is weaker, $R_+=1.25$--$1.27$.
For $b\to u$, the positive-muon selection gives a modest improvement, $R_+=0.95$--$0.97$, while the negative-muon sensitivity is strongly degraded, $R_-=3.71$--$3.75$, reflecting the hierarchy between valence-$u$ and sea-$\bar u$ parton luminosities.
The positive-muon gain remains small because the improved signal-to-background ratio is partly offset by the loss of signal statistics.
If an excess were observed, however, its charge asymmetry would help discriminate between $b\to u\mu\nu$ and $b\to c\mu\nu$ interpretations.
A similar pattern is obtained without the $b$-tag requirement.

The positive- and negative-muon samples could alternatively be treated as separate, statistically independent signal regions and combined in a joint likelihood.
Such an analysis could exploit their different signal-to-background ratios, particularly for the $b\to u$ transition, without discarding either charge category.
A reliable projection would, however, require a dedicated treatment of the correlations among the charge-dependent backgrounds and systematic uncertainties.
An optimized charge-binned analysis could therefore further improve the comparison with low-energy constraints, but is beyond the scope of the present study.

Having established the optimized transverse-mass thresholds and impact of the muon charge identification, we now investigate how the resulting sensitivities depend on the mediator mass.
Since the mediator-mass dependence of the full operator basis has been studied in Refs.~\cite{Iguro:2020keo,Endo:2021lhi}, we use $C_{V_R}^{u_q\mu}$ as a representative example to illustrate the finite-mediator-mass effects.
Figure~\ref{fig:CVR_mass_dependence} shows the resulting limits for the $b\to c$ and $b\to u$ transitions.

The projected limits approach the contact-interaction result as the mediator mass is increased, but the convergence is relatively slow.
At $3\,\mathrm{ab}^{-1}$, reducing the mediator mass from 10 to 2 TeV weakens the $b\to c$ limits by roughly 30--35\% in both selections.
For $b\to u$, the inclusive limit on $|C_{V_R}^{u\mu}|$ changes from about $0.18$ to $0.28$, and the tagged limit from about $0.16$ to $0.22$. 
These changes correspond to roughly 55--60\% and 40--45\%, respectively, relative to the 10 TeV limits.
The mediator-mass dependence is therefore particularly important in the $b\to u$ channel.
We also found that the $C_{S_R}^{u_q\mu}$ and $C_T^{u_q\mu}$ scenarios show qualitatively similar mediator-mass dependence.

\section{\boldmath Conclusion and discussion}
\label{sec:conclusion}
We have investigated the sensitivity of high-$p_T$ muon plus missing-transverse-momentum events at the LHC to semileptonic new-physics contributions to the $b\to c\mu\ov\nu$ and $b\to u\mu\ov\nu$ transitions.
Using detector-level simulations, we compared inclusive and $b$-tagged event selections and evaluated the projected sensitivities to all five dimension-six operators involving left-handed neutrinos.

We find that the $b$-tagging requirement substantially suppresses the SM backgrounds while retaining sensitivities comparable to those of the inclusive selection.
For a representative heavy-mediator benchmark with $m_{\rm NP}=10\,\rm{TeV}$, the $3\,\rm{ab}^{-1}$ benchmark can probe Wilson coefficients at the level of a few times $10^{-2}$ in the $b\to c$ channel and $\mathcal{O}(10^{-1})$ in the $b\to u$ channel. 
The improvement obtained with the $b$-tagged selection depends on the transition and operator and reaches approximately $15\%$ for the most favorable benchmark.
We also investigated the effects of muon-charge selection and a finite mediator mass.
Selecting positive muons provides only a modest improvement in the $b\to u$ channel, although the pronounced charge asymmetry could help distinguish a $b\to u\mu\ov\nu$ signal from a $b\to c\mu\ov\nu$ signal if an excess were observed. 
Finite-mediator-mass effects are substantial for mediator masses of a few TeV, indicating that the approach to the contact-interaction limit is relatively slow.
The mass dependence is particularly pronounced in the $b\to u$ channel. 
These results emphasize the importance of retaining the full mediator propagator when the mediator mass is not far above the characteristic energy scale of the selected events. 

In an experimental analysis, a residual fractional uncertainty $\delta_B$ in the background normalization corresponds to an uncertainty $\delta_B B $ in the expected yield, compared with a Poisson standard deviation
of $\sqrt{B}$.
For comparable values of $\delta_B$ in the two selections, the normalization uncertainty can therefore be more important relative to the statistical fluctuations in the inclusive selection, which has the larger background.
In the highest-$m_T$ regions of the $b$-tagged selection, the small expected event counts motivate the use of the exact Asimov prescription.
A definitive comparison, and especially a statistically consistent combination of the two categories, requires an experimental likelihood incorporating correlated nuisance parameters.
Such an analysis should divide the data into statistically disjoint tagged and untagged categories, rather than directly combining the overlapping inclusive and $b$-tagged selections considered here. 
A joint fit to these exclusive categories could improve the overall sensitivity and probe new-physics effects at a level comparable to current low-energy flavor constraints.
Our results therefore provide concrete motivation for a dedicated experimental search using a $b$-tagged muon and missing transverse momentum.

Additional sensitivity may be obtained by optimizing the $b$-tagging working point rather than fixing it to the benchmark efficiency adopted here.
Such an optimization should balance the increase in signal acceptance against the corresponding mistag backgrounds and their systematic uncertainties.
All numerical results presented in this work are based on simulations at $\sqrt{s}=13\,\rm{TeV}$.
Although center-of-mass energies of $13.6$ and $14\,\rm{TeV}$ are expected to provide somewhat stronger sensitivities, a simple rescaling of the present results would not account for the associated changes in the signal and background kinematics.
A realistic projection would require dedicated simulations at the corresponding collision energy, together with a reoptimization of the event selection and transverse-mass threshold.

Finally, extending the analysis to the electron channel could provide useful control observables and tests of light-lepton flavor universality.
Ratios of electron and muon event yields may benefit from partial cancellations of common uncertainties and could help validate the background modeling and the consistency of the two channels.
Their sensitivity to new physics would nevertheless depend on its lepton-flavor structure:
flavor-nonuniversal contributions could be exposed through the ratio, whereas contributions universal in electrons and muons would have to be probed through the absolute event rates.

\section*{Acknowledgements}
The authors thank Yasuyuki Horii, Ayano Matsushima, and Hiroyasu Yonaha for helpful discussions.
This work is supported by the JST SPRING grant JPMJSP2125 [T.\,B], JSPS KAKENHI Grant Numbers 22K21347 [M.\,E and S.\,I], 24K23939 [S.\,I], and 25K17385 [S.\,I] and the Toyoaki Scholarship Foundation [S.\,I].

\appendix
\section{EFT realizations}
\label{app:EFT_LQ}
We introduce scalar and vector leptoquarks as explicit $t$-channel realizations of the effective interactions in Eq.~\eqref{Eq:effH}, following Ref.~\cite{Iguro:2020keo}.
The general classification of gauge-invariant LQ interactions can be found in Ref.~\cite{Buchmuller:1986zs}.
For our purposes, it is sufficient to specify the component interactions relevant to the muon final state.
We consider a minimal interaction Lagrangian with vector LQ $U_1$ and scalar LQs $R_2^{2/3}$ and $S_1$ as
\begin{align}
\label{eq:LQinteractions}
\mathcal L_{\rm{LQ}}=\,&
\Bigl[ g_\nu^q\bar u_q\gamma_\alpha P_L\nu_\mu +\bar b\gamma_\alpha \bigl(g_L^3 P_L+g_R^3 P_R\bigr)\mu \Bigr]
U_1^\alpha \nonumber\\
&+\Bigl[ r_\nu^q\bar u_qP_L\nu_\mu +\bar b\bigl(r_L^3P_L+r_R^3P_R\bigr)\mu \Bigr]
R_2^{2/3} \nonumber\\
&+\Bigl[ -s_\nu^3\ov\nu_\mu P_R b^c +s_\mu^q\bar\mu P_L u_q^c \Bigr]
S_1 +\text{h.c.}\,.
\end{align}
Here, $b^c$ and $u_q^c$ denote charge-conjugated quark fields.
The superscript $2/3$ denotes the electric charge of the scalar component.
The couplings in Eq.~\eqref{eq:LQinteractions} are treated as independent parameters.
In particular, accommodating both $r_\nu$ and $r_L$ requires additional field content in a gauge-invariant completion, which we do not specify here.

Integrating out these mediators and performing Fierz transformations gives
\begin{align}
\label{eq:LQmatching}
2\sqrt{2}G_F V_{u_q b}C_{V_L}^{u_q\mu} &=\frac{g_\nu^q g_L^{3*}}{m_{U_1}^2}\,, \nonumber\\
2\sqrt{2}G_F V_{u_q b}C_{V_R}^{u_q\mu} &=-\frac{r_\nu^q r_L^{3*}}{2m_{R_2}^2}\,, \nonumber\\
2\sqrt{2}G_F V_{u_q b}C_{S_R}^{u_q\mu} &=-\frac{2g_\nu^q g_R^{3*}}{m_{U_1}^2}\,, \nonumber\\
2\sqrt{2}G_F V_{u_q b}C_{S_L}^{u_q\mu} &=-\frac{s_\nu^{3*}s_\mu^q}{2m_{S_1}^2} -\frac{r_\nu^q r_R^{3*}}{2m_{R_2}^2}\,, \nonumber\\
2\sqrt{2}G_F V_{u_q b}C_T^{u_q\mu} &=\frac{s_\nu^{3*}s_\mu^q}{8m_{S_1}^2} -\frac{r_\nu^q r_R^{3*}}{8m_{R_2}^2}\,,
\end{align}
where $u_q=u,\,c$ for $q=1,2$, and $m_{U_1}$, $m_{S_1}$, and $m_{R_2}$ are the corresponding mediator masses.
The interactions above are used as benchmarks for the specified transitions, rather than as a complete account of all interactions in a gauge-invariant LQ model.

Equation~\eqref{eq:LQmatching} also makes explicit the correlation between the scalar and tensor contributions.
The $S_1$ contribution satisfies $C_{S_L}^{u_q\mu}=-4C_T^{u_q\mu}$, whereas the $R_2^{2/3}$ contribution satisfies $C_{S_L}^{u_q\mu}=4C_T^{u_q\mu}$.
A pure scalar or tensor interaction can therefore be obtained by combining the two contributions.
For a common scalar LQ mass $m_{S_1}=m_{R_2}=m_{\rm{LQ}}$, the choice
\begin{align}
s_\nu^{3*}s_\mu^q = r_\nu^q r_R^{3*}
\end{align}
cancels the tensor coefficient, while
\begin{align}
s_\nu^{3*}s_\mu^q = -r_\nu^q r_R^{3*}
\end{align}
cancels the scalar coefficient.
These choices reproduce the pure-$S_L$ and pure-$T$ benchmarks, respectively, in the contact-interaction limit.
In the collider analysis, we retain the full mediator propagators to evaluate the finite-mass effects.

\section{Cut flows} 
\label{app:cutflow} 
We present the signal and background cut flows for the inclusive and $b$-tagged selections.
All expected yields are normalized to an integrated luminosity of $500\,\rm{fb}^{-1}$ at $\sqrt{s}=13\,\rm{TeV}$.
We first show the charge-inclusive background and signal cut flows for the inclusive selection, followed by the corresponding results for the $b$-tagged selection.
The positive-muon background yields are also presented separately for the two event categories. 
For the positive-muon selection, we additionally require $Q_\mu=+1$ after the common kinematic selections. 
Muon charge misidentification is neglected, and migration between the positive- and negative-muon samples is therefore not included.
The different transverse-mass thresholds shown in the lower blocks of the tables correspond to alternative cumulative selections rather than successive cuts. 
The signal benchmarks are specified in the corresponding table captions.

As a normalization cross-check, we compare the charge-inclusive background yields for the inclusive selection, rescaled to $139\,\rm{fb}^{-1}$, with the ATLAS expectations \cite{ATLAS:2019lsy}.
For $m_T>1\,\rm{TeV}$, we obtain approximately $603$ events, compared with $590$ expected by ATLAS. For $m_T>1.5\,\rm{TeV}$, our yield of $80.9$ events is also close to the approximately $85$--$86$ events obtained by interpolating the ATLAS yields. 
Although the event preselections are not identical, their differences are expected to have a limited impact in the high-$p_T$ region considered here.
This comparison therefore provides a useful normalization cross-check for the charge-inclusive background prediction, but does not validate the individual background components or their extrapolation to the $b$-tagged category.

Table~\ref{tab:BGcutflow_NoQ} presents the background cut flow for the charge-inclusive selection without a jet-multiplicity or flavor-tagging requirement.
The corresponding positive-muon yields are shown in Table~\ref{tab:BGcutflow_positive_NoQ}.

The signal cut flows for the inclusive selection are given in Tables~\ref{tab:signal_cutflow_cb_NoQ} and \ref{tab:signal_cutflow_ub_NoQ} for the $b\to c\mu\ov\nu$ and $b\to u\mu\ov\nu$ interactions, respectively.
Each column corresponds to a single nonzero Wilson coefficient with unit magnitude.
For a fixed coefficient normalization, the tensor benchmark gives the largest event yield, while the vector and scalar benchmarks have smaller and mutually comparable yields.
The lower blocks illustrate the different rates at which the signal samples are reduced as the transverse-mass threshold is increased.

We next present the corresponding cut flows for the $b$-tagged selection.
Table~\ref{tab:BGcutflow_b} shows the charge-inclusive background yields after requiring one to three accepted jets and exactly one $b$-tagged jet. 
Table~\ref{tab:BGcutflow_positive_b} gives the corresponding positive-muon yields.
The $b$-tagging requirement strongly suppresses the $W+\rm{jets}$ background, while the $t\bar t$ contribution remains important at relatively low transverse-mass thresholds.
At higher thresholds, the $t\bar t$ component decreases rapidly and $W+\rm{jets}$ again becomes the dominant background.
The surviving $W+\mathrm{jets}$ yield after the $N_b=1$ requirement cannot be accounted for by the light-jet mistag probability alone. 
It may receive contributions from genuine heavy-flavor jets produced during parton showering, including $g\to b\bar b$, as well as from charm-jet mistags and the heavy-flavor matrix-element components of the tau-mediated sample.

The signal cut flows for the $b$-tagged selection are shown in Tables~\ref{tab:signal_cutflow_cb_plus_b_NoQ} and \ref{tab:signal_cutflow_ub_plus_b_NoQ} for the $b\to c\mu\ov\nu$ and $b\to u\mu\ov\nu$ interactions, respectively.
Compared with the inclusive selection, the jet-multiplicity and $b$-tagging requirements reduce the signal yields, but the corresponding background suppression is substantially stronger.
This difference underlies the improved Wilson-coefficient sensitivity of the $b$-tagged category at high luminosity.\\

\begin{table*}[t]
\centering
\begingroup \small
\setlength{\tabcolsep}{4pt}
\renewcommand{\arraystretch}{1.25}
\begin{tabular}{lrrrrrr}
\hline\hline
Selection & $t\bar t$ & $tW$ & $W+\rm{jets}$ & $VV$ & $Z/\gamma^*\to\tau\tau$ & Total \\
\hline
Before analysis cuts & $6.59\times10^{6}$ & $3.71\times10^{4}$ & $4.57\times10^{5}$ & $4.42\times10^{3}$ & $7.24\times10^{3}$ & $7.09\times10^{6}$ \\
$N_\mu=1$, $N_e=0$ & $3.86\times10^{6}$ & $2.29\times10^{4}$ & $3.70\times10^{5}$ & $3.91\times10^{3}$ & $2.02\times10^{3}$ & $4.26\times10^{6}$ \\
$p_{T,\mu}>70\,\rm{GeV}$, $|\eta_\mu|<2.1$ & $1.12\times10^{6}$ & $1.06\times10^{4}$ & $2.92\times10^{5}$ & $3.86\times10^{3}$ & $1.23\times10^{3}$ & $1.43\times10^{6}$ \\
$\Slash{E}_T>150\,\rm{GeV}$ & $2.59\times10^{5}$ & $9.87\times10^{3}$ & $2.13\times10^{5}$ & $3.58\times10^{3}$ & 312 & $4.85\times10^{5}$ \\
$0.7<p_{T,\mu}/\Slash{E}_T<1.3$ & $5.77\times10^{4}$ & $2.03\times10^{3}$ & $1.28\times10^{5}$ & $1.92\times10^{3}$ & 175 & $1.90\times10^{5}$ \\
$\left|\Delta\phi\bigl(\mu,\vec p_T^{\,\rm{miss}}\bigr)\right|>2.4$ & $1.90\times10^{4}$ & 1.52 & $7.81\times10^{4}$ & 201 & 142 & $9.75\times10^{4}$ \\
\hline
$m_T>700\,\rm{GeV}$ & 286 & 0.0328 & $9.76\times10^{3}$ & 57.4 & 3.28 & $1.01\times10^{4}$ \\
$m_T>1000\,\rm{GeV}$ & 40.7 & 0 & $2.11\times10^{3}$ & 18.4 & 0.502 & $2.17\times10^{3}$ \\
$m_T>1500\,\rm{GeV}$ & 0.217 & 0 & 287 & 3.65 & 0.0560 & 291 \\
$m_T>2000\,\rm{GeV}$ & 0.0417 & 0 & 58.1 & 0.922 & 0.0117 & 59.1 \\
\hline\hline
\end{tabular}
\endgroup
\caption{
Background cut flow for the inclusive $\mu\nu$ selection at $\sqrt{s}=13\,\rm{TeV}$ and an integrated luminosity of $500\,\rm{fb}^{-1}$.
No jet multiplicity or flavor-tagging requirement is imposed, and both muon charges are included.
The upper block gives sequential cuts; each row in the lower block instead applies an alternative cumulative transverse-mass threshold after all upper-block cuts.
The ten simulated background samples are combined into the five process groups shown, with their sum in the last column.
The $t\bar t$ column includes all five decay categories, and the $W+\rm{jets}$ column includes direct-muon and tau-mediated contributions.
Entries include the branching-fraction factors used in the analysis and are displayed to three significant figures.
A zero indicates no surviving Monte Carlo (MC) events, not a vanishing physical background.}
\label{tab:BGcutflow_NoQ}
\end{table*}

\begin{table*}[t]
\centering
\begingroup \small
\setlength{\tabcolsep}{4pt}
\renewcommand{\arraystretch}{1.25}
\begin{tabular}{lrrrrrr}
\hline\hline
Selection & $t\bar t$ & $tW$ & $W+\rm{jets}$ & $VV$ & $Z/\gamma^*\to\tau\tau$ & Total \\
\hline
Pre-$m_T$ cuts, both charges & $1.90\times10^{4}$ & 1.52 & $7.81\times10^{4}$ & 201 & 142 & $9.75\times10^{4}$ \\
Additional $Q_\mu=+1$ & $9.69\times10^{3}$ & 0.802 & $5.24\times10^{4}$ & 114 & 87.8 & $6.23\times10^{4}$ \\
\hline
$m_T>700\,\rm{GeV}$ & 133 & 0.0164 & $6.79\times10^{3}$ & 32.2 & 1.94 & $6.95\times10^{3}$ \\
$m_T>1000\,\rm{GeV}$ & 15.2 & 0 & $1.50\times10^{3}$ & 10.3 & 0.289 & $1.53\times10^{3}$ \\
$m_T>1500\,\rm{GeV}$ & 0.122 & 0 & 213 & 2.05 & 0.0303 & 215 \\
$m_T>2000\,\rm{GeV}$ & 0.0185 & 0 & 44.4 & 0.511 & $\simeq 0$ & 44.9 \\
\hline\hline
\end{tabular}
\endgroup
\caption{
Background yields for the positive-muon inclusive selection. 
The selection and normalization conventions are the same as in Table~\ref{tab:BGcutflow_NoQ}. 
The first row gives the yield after all pre-$m_T$ cuts with both charges, the second additionally requires $Q_\mu=+1$, and the remaining rows apply alternative cumulative transverse-mass thresholds after the charge requirement.
Muon charge misidentification is neglected.
Numbers of $\mathcal{O}(10^{-3})$ or less are expressed as $\simeq 0$ since they will be negligible even in the HL-LHC.
}
\label{tab:BGcutflow_positive_NoQ}
\end{table*}

\begin{table*}[t]
\centering
\begingroup \small
\setlength{\tabcolsep}{4pt}
\renewcommand{\arraystretch}{1.25}
\begin{tabular}{lrrrrr}
\hline\hline
Selection & $|C_{V_L}^{c\mu}|=1$ & $|C_{V_R}^{c\mu}|=1$ & $|C_{S_L}^{c\mu}|=1$ & $|C_{S_R}^{c\mu}|=1$ & $|C_{T}^{c\mu}|=1$ \\[2pt]
\hline
Before analysis cuts & $3.21\times10^{4}$ & $2.95\times10^{4}$ & $2.23\times10^{4}$ & $2.24\times10^{4}$ & $1.08\times10^{5}$ \\
$N_\mu=1$, $N_e=0$ & $2.84\times10^{4}$ & $2.59\times10^{4}$ & $1.97\times10^{4}$ & $1.98\times10^{4}$ & $9.45\times10^{4}$ \\
$p_{T,\mu}>70\,\rm{GeV}$, $|\eta_\mu|<2.1$ & $2.76\times10^{4}$ & $2.51\times10^{4}$ & $1.92\times10^{4}$ & $1.93\times10^{4}$ & $9.09\times10^{4}$ \\
$\Slash{E}_T>150\,\rm{GeV}$ & $2.76\times10^{4}$ & $2.51\times10^{4}$ & $1.92\times10^{4}$ & $1.93\times10^{4}$ & $9.05\times10^{4}$ \\
$0.7<p_{T,\mu}/\Slash{E}_T<1.3$ & $2.47\times10^{4}$ & $2.23\times10^{4}$ & $1.75\times10^{4}$ & $1.76\times10^{4}$ & $7.32\times10^{4}$ \\
$\left|\Delta\phi\bigl(\mu,\vec p_T^{\,\rm{miss}}\bigr)\right|>2.4$ & $2.44\times10^{4}$ & $2.19\times10^{4}$ & $1.73\times10^{4}$ & $1.74\times10^{4}$ & $6.83\times10^{4}$ \\
\hline
$m_T>700\,\rm{GeV}$ & $1.26\times10^{4}$ & $1.15\times10^{4}$ & $9.15\times10^{3}$ & $9.23\times10^{3}$ & $3.27\times10^{4}$ \\
$m_T>1000\,\rm{GeV}$ & $6.49\times10^{3}$ & $5.98\times10^{3}$ & $4.85\times10^{3}$ & $4.94\times10^{3}$ & $1.56\times10^{4}$ \\
$m_T>1500\,\rm{GeV}$ & $2.25\times10^{3}$ & $2.08\times10^{3}$ & $1.72\times10^{3}$ & $1.78\times10^{3}$ & $4.63\times10^{3}$ \\
$m_T>2000\,\rm{GeV}$ & 781 & 736 & 601 & 638 & $1.40\times10^{3}$ \\ 
\hline\hline
\end{tabular}
\endgroup
\caption{
Signal cut flow for the inclusive selection associated with the $b\to c\mu\ov\nu$ interactions at $\sqrt{s}=13\,\rm{TeV}$ and an integrated luminosity of $500\,\rm{fb}^{-1}$.
Each column corresponds to one nonzero NP Wilson coefficient with unit magnitude, with all other NP coefficients set to zero.
Both muon charges are included, and no jet multiplicity or flavor-tagging requirement is imposed.
All benchmarks use mediator masses of $10\,\rm{TeV}$ and retain the full propagators; SM--NP interference is neglected.
The upper block gives sequential cuts, while the lower block gives alternative cumulative transverse-mass selections.
The first row refers to the samples after generation cuts and shower matching but before analysis cuts.
Entries are displayed to three significant figures.
}
\label{tab:signal_cutflow_cb_NoQ}
\end{table*}

\begin{table*}[t]
\centering
\begingroup \small
\setlength{\tabcolsep}{4pt}
\renewcommand{\arraystretch}{1.25}
\begin{tabular}{lrrrrr}
\hline\hline
Selection & $|C_{V_L}^{u\mu}|=1$ & $|C_{V_R}^{u\mu}|=1$ & $|C_{S_L}^{u\mu}|=1$ & $|C_{S_R}^{u\mu}|=1$ & $|C_{T}^{u\mu}|=1$ \\[2pt]
\hline
Before analysis cuts & $3.29\times10^{3}$ & $2.97\times10^{3}$ & $2.24\times10^{3}$ & $2.26\times10^{3}$ & $1.15\times10^{4}$ \\
$N_\mu=1$, $N_e=0$ & $2.89\times10^{3}$ & $2.40\times10^{3}$ & $1.90\times10^{3}$ & $1.92\times10^{3}$ & $9.49\times10^{3}$ \\
$p_{T,\mu}>70\,\rm{GeV}$, $|\eta_\mu|<2.1$ & $2.83\times10^{3}$ & $2.20\times10^{3}$ & $1.81\times10^{3}$ & $1.83\times10^{3}$ & $8.90\times10^{3}$ \\
$\Slash{E}_T>150\,\rm{GeV}$ & $2.83\times10^{3}$ & $2.20\times10^{3}$ & $1.81\times10^{3}$ & $1.83\times10^{3}$ & $8.86\times10^{3}$ \\
$0.7<p_{T,\mu}/\Slash{E}_T<1.3$ & $2.53\times10^{3}$ & $1.95\times10^{3}$ & $1.65\times10^{3}$ & $1.66\times10^{3}$ & $7.15\times10^{3}$ \\
$\left|\Delta\phi\bigl(\mu,\vec p_T^{\,\rm{miss}}\bigr)\right|>2.4$ & $2.49\times10^{3}$ & $1.92\times10^{3}$ & $1.63\times10^{3}$ & $1.65\times10^{3}$ & $6.71\times10^{3}$ \\
\hline
$m_T>700\,\rm{GeV}$ & $1.61\times10^{3}$ & $1.32\times10^{3}$ & $1.10\times10^{3}$ & $1.11\times10^{3}$ & $4.14\times10^{3}$ \\
$m_T>1000\,\rm{GeV}$ & $1.00\times10^{3}$ & 863 & 714 & 726 & $2.47\times10^{3}$ \\
$m_T>1500\,\rm{GeV}$ & 452 & 405 & 336 & 345 & $1.01\times10^{3}$ \\
$m_T>2000\,\rm{GeV}$ & 196 & 180 & 150 & 157 & 396 \\
\hline\hline
\end{tabular}
\endgroup
\caption{
Signal cut flow for the inclusive selection associated with the $b\to u\mu\ov\nu$ interactions.
The benchmark definition, normalization, selection sequence, and rounding conventions are the same as in Table~\ref{tab:signal_cutflow_cb_NoQ}.
}
\label{tab:signal_cutflow_ub_NoQ}
\end{table*}

\begin{table*}[t]
\centering
\begingroup \small
\setlength{\tabcolsep}{4pt}
\renewcommand{\arraystretch}{1.25}
\begin{tabular}{lrrrrrr}
\hline\hline
Selection & $t\bar t$ & $tW$ & $W+\rm{jets}$ & $VV$ & $Z/\gamma^*\to\tau\tau$ & Total \\
\hline
Before analysis cuts & $6.59\times10^{6}$ & $3.71\times10^{4}$ & $4.57\times10^{5}$ & $4.42\times10^{3}$ & $7.24\times10^{3}$ & $7.09\times10^{6}$ \\
$1\leq N_j\leq3$ & $3.34\times10^{6}$ & $1.53\times10^{4}$ & $3.13\times10^{5}$ & $3.16\times10^{3}$ & $4.78\times10^{3}$ & $3.68\times10^{6}$ \\
$N_b=1$ & $1.68\times10^{6}$ & $7.00\times10^{3}$ & $6.42\times10^{3}$ & 53.1 & 55.4 & $1.70\times10^{6}$ \\
$N_\mu=1$, $N_e=0$ & $1.05\times10^{6}$ & $4.61\times10^{3}$ & $5.31\times10^{3}$ & 48.3 & 16.4 & $1.06\times10^{6}$ \\
$p_{T,\mu}>70\,\rm{GeV}$, $|\eta_\mu|<2.1$ & $2.83\times10^{5}$ & $2.16\times10^{3}$ & $4.10\times10^{3}$ & 47.8 & 10.6 & $2.89\times10^{5}$ \\
$\Slash{E}_T>150\,\rm{GeV}$ & $4.19\times10^{4}$ & $2.00\times10^{3}$ & $2.79\times10^{3}$ & 44.0 & 3.86 & $4.67\times10^{4}$ \\
$0.7<p_{T,\mu}/\Slash{E}_T<1.3$ & $1.08\times10^{4}$ & 428 & $1.24\times10^{3}$ & 22.3 & 1.50 & $1.25\times10^{4}$ \\
$\left|\Delta\phi\bigl(\mu,\vec p_T^{\,\rm{miss}}\bigr)\right|>2.4$ & $5.85\times10^{3}$ & 0.256 & 336 & 1.36 & 0.900 & $6.19\times10^{3}$ \\
\hline
$m_T>700\,\rm{GeV}$ & 74.7 & 0 & 66.1 & 0.446 & 0.0263 & 141 \\
$m_T>1000\,\rm{GeV}$ & 11.2 & 0 & 17.5 & 0.139 & $\simeq 0$ & 28.9 \\
$m_T>1500\,\rm{GeV}$ & 0.0643 & 0 & 3.16 & 0.0292 & $\simeq 0$ & 3.26 \\
$m_T>2000\,\rm{GeV}$ & 0.0160 & 0 & 0.619 & $\simeq 0$ & $\simeq 0$ & 0.641 \\
\hline\hline
\end{tabular}
\endgroup
\caption{
Background cut flow for the $b$-tagged selection at $\sqrt{s}=13\,\rm{TeV}$ and an integrated luminosity of $500\,\rm{fb}^{-1}$.
Both muon charges are included.
In addition to the common kinematic selections, one to three accepted jets and exactly one $b$-tagged jet are required.
The sequential-cut, transverse-mass, process-grouping, normalization, rounding, and zero-entry conventions are the same as in Table~\ref{tab:BGcutflow_NoQ}.
}
\label{tab:BGcutflow_b}
\end{table*}

\begin{table*}[t]
\centering
\begingroup \small
\setlength{\tabcolsep}{4pt}
\renewcommand{\arraystretch}{1.25}
\begin{tabular}{lrrrrrr}
\hline\hline
Selection & $t\bar t$ & $tW$ & $W+\rm{jets}$ & $VV$ & $Z/\gamma^*\to\tau\tau$ & Total \\
\hline
Pre-$m_T$ cuts, both charges & $5.85\times10^{3}$ & 0.256 & 336 & 1.36 & 0.900 & $6.19\times10^{3}$ \\
Additional $Q_\mu=+1$ & $3.01\times10^{3}$ & 0.116 & 228 & 0.764 & 0.515 & $3.23\times10^{3}$ \\
\hline
$m_T>700\,\rm{GeV}$ & 36.6 & 0 & 46.7 & 0.245 & 0.0137 & 83.6 \\
$m_T>1000\,\rm{GeV}$ & 4.57 & 0 & 12.5 & 0.0811 & $\simeq 0$ & 17.2 \\
$m_T>1500\,\rm{GeV}$ & 0.0363 & 0 & 2.42 & 0.0170 & $\simeq 0$ & 2.47 \\
$m_T>2000\,\rm{GeV}$ & 0.00806 & 0 & 0.477 & 0.00439 & $\simeq 0$ & 0.489 \\
\hline\hline
\end{tabular}
\endgroup
\caption{
Background yields for the positive-muon $b$-tagged selection.
The selection and normalization conventions are the same as in Table~\ref{tab:BGcutflow_b}.
The first row gives the yield after all pre-$m_T$ cuts with both charges, the second additionally requires $Q_\mu=+1$, and the remaining rows apply alternative cumulative transverse-mass thresholds after the charge requirement.
Muon charge misidentification is neglected.
}
\label{tab:BGcutflow_positive_b}
\end{table*}

\begin{table*}[t]
\centering
\begingroup \small
\setlength{\tabcolsep}{4pt}
\renewcommand{\arraystretch}{1.25}
\begin{tabular}{lrrrrr}
\hline\hline
Selection & $|C_{V_L}^{c\mu}|=1$ & $|C_{V_R}^{c\mu}|=1$ & $|C_{S_L}^{c\mu}|=1$ & $|C_{S_R}^{c\mu}|=1$ & $|C_{T}^{c\mu}|=1$ \\[2pt]
\hline
Before analysis cuts & $3.21\times10^{4}$ & $2.95\times10^{4}$ & $2.23\times10^{4}$ & $2.24\times10^{4}$ & $1.08\times10^{5}$ \\
$1\leq N_j\leq3$ & $2.15\times10^{4}$ & $1.82\times10^{4}$ & $1.35\times10^{4}$ & $1.36\times10^{4}$ & $6.97\times10^{4}$ \\
$N_b=1$ & $4.22\times10^{3}$ & $4.65\times10^{3}$ & $3.19\times10^{3}$ & $3.24\times10^{3}$ & $1.97\times10^{4}$ \\
$N_\mu=1$, $N_e=0$ & $3.78\times10^{3}$ & $4.12\times10^{3}$ & $2.84\times10^{3}$ & $2.88\times10^{3}$ & $1.75\times10^{4}$ \\
$p_{T,\mu}>70\,\rm{GeV}$, $|\eta_\mu|<2.1$ & $3.71\times10^{3}$ & $3.98\times10^{3}$ & $2.77\times10^{3}$ & $2.82\times10^{3}$ & $1.69\times10^{4}$ \\
$\Slash{E}_T>150\,\rm{GeV}$ & $3.70\times10^{3}$ & $3.97\times10^{3}$ & $2.77\times10^{3}$ & $2.81\times10^{3}$ & $1.68\times10^{4}$ \\
$0.7<p_{T,\mu}/\Slash{E}_T<1.3$ & $3.14\times10^{3}$ & $3.26\times10^{3}$ & $2.39\times10^{3}$ & $2.42\times10^{3}$ & $1.22\times10^{4}$ \\
$\left|\Delta\phi\bigl(\mu,\vec p_T^{\,\rm{miss}}\bigr)\right|>2.4$ & $3.07\times10^{3}$ & $3.17\times10^{3}$ & $2.36\times10^{3}$ & $2.38\times10^{3}$ & $1.09\times10^{4}$ \\
\hline
$m_T>700\,\rm{GeV}$ & $1.61\times10^{3}$ & $1.73\times10^{3}$ & $1.30\times10^{3}$ & $1.32\times10^{3}$ & $5.36\times10^{3}$ \\
$m_T>1000\,\rm{GeV}$ & 806 & 891 & 686 & 704 & $2.53\times10^{3}$ \\
$m_T>1500\,\rm{GeV}$ & 266 & 299 & 235 & 246 & 718 \\
$m_T>2000\,\rm{GeV}$ & 89.5 & 104 & 79.1 & 87.0 & 208 \\
\hline\hline
\end{tabular}
\endgroup
\caption{
Signal cut flow for the $b$-tagged selection associated with the $b\to c\mu\ov\nu$ interactions.
The signal benchmark and normalization conventions are the same as in Table~\ref{tab:signal_cutflow_cb_NoQ}; the additional jet requirements are $1\leq N_j\leq3$ and $N_b=1$.
The upper block gives sequential cuts, while the lower block gives alternative cumulative transverse-mass selections.
Entries are displayed to three significant figures.
}
\label{tab:signal_cutflow_cb_plus_b_NoQ}
\end{table*}

\begin{table*}[t]
\centering
\begingroup \small
\setlength{\tabcolsep}{4pt}
\renewcommand{\arraystretch}{1.25}
\begin{tabular}{lrrrrr}
\hline\hline
Selection & $|C_{V_L}^{u\mu}|=1$ & $|C_{V_R}^{u\mu}|=1$ & $|C_{S_L}^{u\mu}|=1$ & $|C_{S_R}^{u\mu}|=1$ & $|C_{T}^{u\mu}|=1$ \\[2pt]
\hline
Before analysis cuts & $3.29\times10^{3}$ & $2.97\times10^{3}$ & $2.24\times10^{3}$ & $2.26\times10^{3}$ & $1.15\times10^{4}$ \\
$1\leq N_j\leq3$ & $2.23\times10^{3}$ & $1.85\times10^{3}$ & $1.37\times10^{3}$ & $1.39\times10^{3}$ & $7.37\times10^{3}$ \\
$N_b=1$ & 510 & 560 & 391 & 394 & $2.48\times10^{3}$ \\
$N_\mu=1$, $N_e=0$ & 452 & 458 & 334 & 337 & $2.09\times10^{3}$ \\
$p_{T,\mu}>70\,\rm{GeV}$, $|\eta_\mu|<2.1$ & 443 & 417 & 317 & 320 & $1.97\times10^{3}$ \\
$\Slash{E}_T>150\,\rm{GeV}$ & 443 & 416 & 317 & 320 & $1.95\times10^{3}$ \\
$0.7<p_{T,\mu}/\Slash{E}_T<1.3$ & 377 & 343 & 274 & 277 & $1.40\times10^{3}$ \\
$\left|\Delta\phi\bigl(\mu,\vec p_T^{\,\rm{miss}}\bigr)\right|>2.4$ & 369 & 334 & 269 & 273 & $1.24\times10^{3}$ \\
\hline
$m_T>700\,\rm{GeV}$ & 237 & 234 & 183 & 186 & 781 \\
$m_T>1000\,\rm{GeV}$ & 143 & 150 & 118 & 119 & 457 \\
$m_T>1500\,\rm{GeV}$ & 60.9 & 67.9 & 53.5 & 54.1 & 180 \\
$m_T>2000\,\rm{GeV}$ & 25.5 & 28.5 & 23.0 & 23.5 & 68.2 \\
\hline\hline
\end{tabular}
\endgroup
\caption{
Signal cut flow for the $b$-tagged selection associated with the $b\to u\mu\ov\nu$ interactions.
The benchmark definition, normalization, jet requirements, selection sequence, and rounding conventions are the same as in Table~\ref{tab:signal_cutflow_cb_plus_b_NoQ}.
}
\label{tab:signal_cutflow_ub_plus_b_NoQ}
\end{table*}

\section{Additional figures} 
\label{app:AF} 

\begin{figure*}[t]
\centering 
\includegraphics[width=0.4\textwidth]{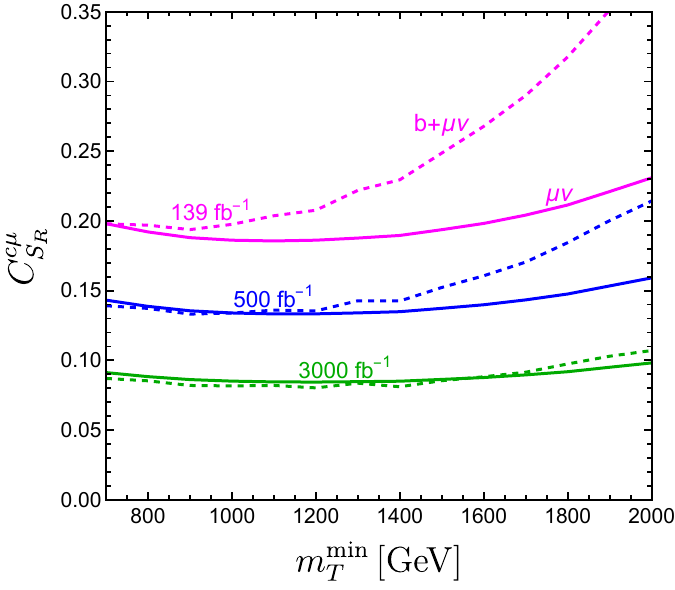}
~~~~~~\includegraphics[width=0.395\textwidth]{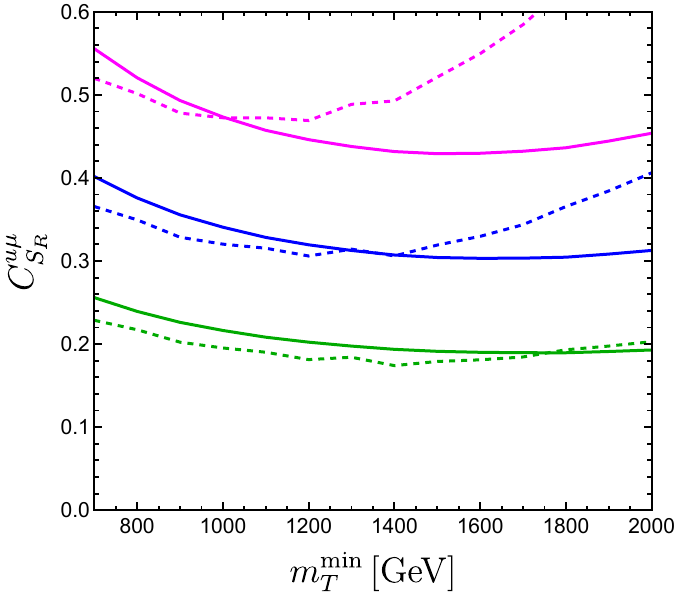} \\ \vspace{10pt}
\includegraphics[width=0.4\textwidth]{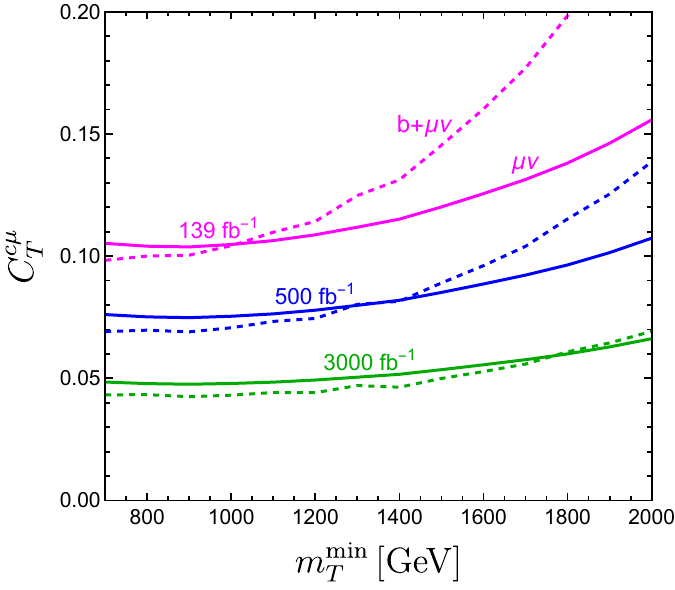}
~~~~~~\includegraphics[width=0.402\textwidth]{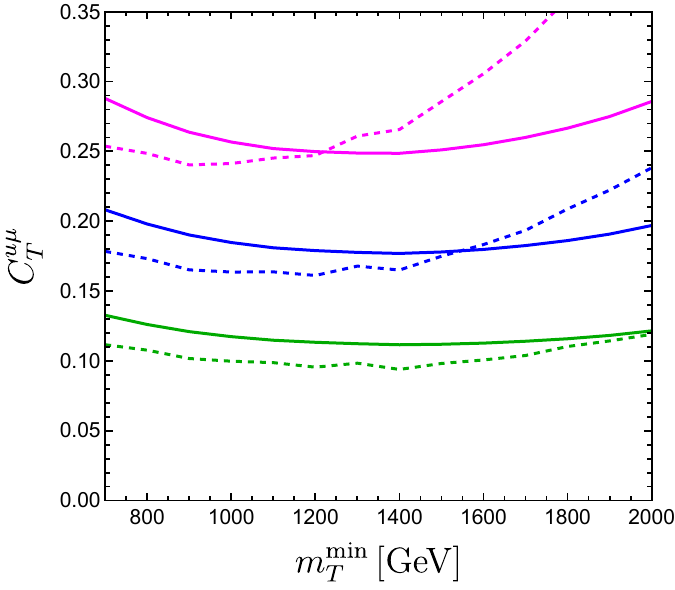}
\caption{ 
Expected one-sided 95\% CL upper limits on $|C_{S_R}^{c\mu}|$ (top-left), $|C_{S_R}^{u\mu}|$ (top-right), $|C_{T}^{c\mu}|$ (bottom-left) and $|C_{T}^{u\mu}|$ (bottom-right) as functions of the lower transverse-mass threshold $m_T^{\min}$.
See caption of Fig.~\ref{fig:CVR_mTmin_dependence} for further description.
}
\label{fig:CSRCT_mTmin_dependence}
\end{figure*}

For completeness, Fig.~\ref{fig:CSRCT_mTmin_dependence} shows the $m_T^{\min}$ dependence of the expected limits for the $C_{S_R}^{u_q\mu}$ and $C_T^{u_q\mu}$ scenarios.
As in the representative $C_{V_R}^{u_q\mu}$ case discussed in the main text, the sensitivity results from a competition between background suppression at larger $m_T^{\min}$ and the corresponding loss of signal events.
The selections with a $b$-tag requirement generally remain competitive at lower values of $m_T^{\min}$ because of their more efficient background suppression.
The locations of the minima depend on the transition, luminosity, and tagging category, but the minima are typically broad.
The optimized sensitivities are therefore stable against moderate variations of the transverse-mass threshold. 
The $C_{S_R}^{u_q\mu}$ scenario follows the same overall pattern as the representative $C_{V_R}^{u_q\mu}$ example. 
The tensor scenario also exhibits a broad optimized region, but its detailed $m_T^{\min}$ dependence and preferred thresholds differ somewhat because of the distinct angular structure of the tensor interaction, as discussed in the main text.

\bibliographystyle{utphys28mod}
\bibliography{refs}

@article{Allwicher:2024mzw,
    author = "Allwicher, Lukas and Faroughy, Darius A. and Martines, Matheus and Sumensari, Olcyr and Wilsch, Felix",
    title = "{On the EFT validity for Drell{\textendash}Yan tails at the LHC}",
    eprint = "2412.14162",
    archivePrefix = "arXiv",
    primaryClass = "hep-ph",
    reportNumber = "TTK-24-53, P3H-24-094, DESY-24-217",
    doi = "10.1140/epjc/s10052-025-14171-4",
    journal = "Eur. Phys. J. C",
    volume = "85",
    number = "4",
    pages = "463",
    year = "2025"
}

@article{Allwicher:2022mcg,
    author = "Allwicher, Lukas and Faroughy, Darius. A. and Jaffredo, Florentin and Sumensari, Olcyr and Wilsch, Felix",
    title = "{HighPT: A tool for~
high-$p_T$
Drell-Yan tails beyond the standard model}",
    eprint = "2207.10756",
    archivePrefix = "arXiv",
    primaryClass = "hep-ph",
    reportNumber = "ZU-TH-29/22",
    doi = "10.1016/j.cpc.2023.108749",
    journal = "Comput. Phys. Commun.",
    volume = "289",
    pages = "108749",
    year = "2023"
}

@article{Allwicher:2022gkm,
    author = "Allwicher, Lukas and Faroughy, Darius A. and Jaffredo, Florentin and Sumensari, Olcyr and Wilsch, Felix",
    title = "{Drell-Yan tails beyond the Standard Model}",
    eprint = "2207.10714",
    archivePrefix = "arXiv",
    primaryClass = "hep-ph",
    doi = "10.1007/JHEP03(2023)064",
    journal = "JHEP",
    volume = "03",
    pages = "064",
    year = "2023"
}

@article{Blanke:2022pjy,
    author = "Blanke, Monika and Iguro, Syuhei and Zhang, Hantian",
    title = "{Towards ruling out the charged Higgs interpretation of the $ {R}_{D^{\left(\ast \right)}} $ anomaly}",
    eprint = "2202.10468",
    archivePrefix = "arXiv",
    primaryClass = "hep-ph",
    reportNumber = "P3H-22-018, TTP22-010",
    doi = "10.1007/JHEP06(2022)043",
    journal = "JHEP",
    volume = "06",
    pages = "043",
    year = "2022"
}

@article{Iguro:2022uzz,
    author = "Iguro, Syuhei",
    title = "{Revival of H- interpretation of RD(*) anomaly and closing low mass window}",
    eprint = "2201.06565",
    archivePrefix = "arXiv",
    primaryClass = "hep-ph",
    reportNumber = "P3H-22-010, TTP22-004",
    doi = "10.1103/PhysRevD.105.095011",
    journal = "Phys. Rev. D",
    volume = "105",
    number = "9",
    pages = "095011",
    year = "2022"
}

@article{Jaffredo:2021ymt,
    author = "Jaffredo, Florentin",
    title = "{Revisiting mono-tau tails at the LHC}",
    eprint = "2112.14604",
    archivePrefix = "arXiv",
    primaryClass = "hep-ph",
    doi = "10.1140/epjc/s10052-022-10504-9",
    journal = "Eur. Phys. J. C",
    volume = "82",
    number = "6",
    pages = "541",
    year = "2022"
}

@techreport{CMS-DP-2025-081,
    author        = {{CMS Collaboration}},
    collaboration = {CMS},
    title         = {{Flavour tagging performance of the updated Unified
                      Particle Transformer algorithm with the CMS experiment
                      at $\sqrt{s}=13.6$ TeV}},
    number        = {CMS-DP-2025-081},
    url           = {https://cds.cern.ch/record/2948917}
}

@techreport{ATLAS:2026vyw,
    author        = {{ATLAS Collaboration}},
    collaboration = {ATLAS},
    title         = {{GN3: Multi-task, Multi-modal Transformers for
                      Jet Flavour Tagging in ATLAS}},
    number        = {ATL-PHYS-PUB-2026-001},
    url           = {https://cds.cern.ch/record/2953652}
}

@article{PDG26,
    author = "Takahashi, F. and others",
    collaboration = "Particle Data Group",
    title = "{Review of Particle Physics}",
    doi = "10.1142/s0217751x26300115",
    journal = "Int. J. Mod. Phys. A",
    volume = "41",
    number = "22",
    pages = "2630011",
    year = "2026"
}

@article{Endo:2021lhi,
    author = "Endo, Motoi and Iguro, Syuhei and Kitahara, Teppei and Takeuchi, Michihisa and Watanabe, Ryoutaro",
    title = "{Non-resonant new physics search at the LHC for the b {\textrightarrow} c{\ensuremath{\tau}}{\ensuremath{\nu}} anomalies}",
    eprint = "2111.04748",
    archivePrefix = "arXiv",
    primaryClass = "hep-ph",
    reportNumber = "IPMU21-0074, KEK-TH-2366, OU-HET-1115, P3H-21-090, TTP21-046",
    doi = "10.1007/JHEP02(2022)106",
    journal = "JHEP",
    volume = "02",
    pages = "106",
    year = "2022"
}

@article{Fang:2026hru,
    author = "Fang, Wen-Sheng and Iguro, Syuhei and Li, Xin-Qiang and Sain, Ria and Watanabe, Ryoutaro and Zhang, Ben-Liang",
    title = "{$|V_{cb}|$ determinations from $\bar{B} \to D^{(*)} \ell \bar \nu$ decays within the SM and beyond}",
    eprint = "2606.17138",
    archivePrefix = "arXiv",
    primaryClass = "hep-ph",
    month = "6",
    year = "2026"
}

@article{Carvunis:2025vab,
    author = {Carvunis, Alexandre and Finauri, Gael and Gambino, Paolo and Jung, Martin and M{\"a}chler, Sandro},
    title = "{New Physics in inclusive semileptonic B decays}",
    eprint = "2507.22123",
    archivePrefix = "arXiv",
    primaryClass = "hep-ph",
    doi = "10.1007/JHEP01(2026)037",
    journal = "JHEP",
    volume = "01",
    pages = "037",
    year = "2026"
}

@article{Iguro:2020cpg,
    author = "Iguro, Syuhei and Watanabe, Ryoutaro",
    title = "{Bayesian fit analysis to full distribution data of $ \overline{\mathrm{B}}\to {\mathrm{D}}^{\left(\ast \right)}\mathrm{\ell}\overline{\nu }:\left|{\mathrm{V}}_{\mathrm{cb}}\right| $ determination and new physics constraints}",
    eprint = "2004.10208",
    archivePrefix = "arXiv",
    primaryClass = "hep-ph",
    doi = "10.1007/JHEP08(2020)006",
    journal = "JHEP",
    volume = "08",
    number = "08",
    pages = "006",
    year = "2020"
}

@article{Cabibbo:1963yz,
    author = "Cabibbo, Nicola",
    title = "{Unitary Symmetry and Leptonic Decays}",
    doi = "10.1103/PhysRevLett.10.531",
    journal = "Phys. Rev. Lett.",
    volume = "10",
    pages = "531--533",
    year = "1963"
}

@article{Kobayashi:1973fv,
    author = "Kobayashi, Makoto and Maskawa, Toshihide",
    title = "{CP Violation in the Renormalizable Theory of Weak Interaction}",
    reportNumber = "KUNS-242",
    doi = "10.1143/PTP.49.652",
    journal = "Prog. Theor. Phys.",
    volume = "49",
    pages = "652--657",
    year = "1973"
}

@article{Greljo:2018tzh,
    author = "Greljo, Admir and Martin Camalich, Jorge and Ruiz-\'Alvarez, Jos\'e David",
    title = "{Mono-$\tau$ Signatures at the LHC Constrain Explanations of $B$-decay Anomalies}",
    eprint = "1811.07920",
    archivePrefix = "arXiv",
    primaryClass = "hep-ph",
    doi = "10.1103/PhysRevLett.122.131803",
    journal = "Phys. Rev. Lett.",
    volume = "122",
    number = "13",
    pages = "131803",
    year = "2019"
}

@article{Dumont:2016xpj,
    author = "Dumont, B\'eranger and Nishiwaki, Kenji and Watanabe, Ryoutaro",
    title = "{LHC constraints and prospects for $S_1$ scalar leptoquark explaining the $\bar B \to D^{(*)} \tau \bar\nu$ anomaly}",
    eprint = "1603.05248",
    archivePrefix = "arXiv",
    primaryClass = "hep-ph",
    reportNumber = "KIAS-P16023, CTPU-16-07",
    doi = "10.1103/PhysRevD.94.034001",
    journal = "Phys. Rev. D",
    volume = "94",
    number = "3",
    pages = "034001",
    year = "2016"
}

@article{Altmannshofer:2017poe,
    author = "Altmannshofer, Wolfgang and Bhupal Dev, P. S. and Soni, Amarjit",
    title = "{$R_{D^{(*)}}$ anomaly: A possible hint for natural supersymmetry with $R$-parity violation}",
    eprint = "1704.06659",
    archivePrefix = "arXiv",
    primaryClass = "hep-ph",
    doi = "10.1103/PhysRevD.96.095010",
    journal = "Phys. Rev. D",
    volume = "96",
    number = "9",
    pages = "095010",
    year = "2017"
}

@article{Iguro:2017ysu,
    author = "Iguro, Syuhei and Tobe, Kazuhiro",
    title = "{$R(D^{(*)})$ in a general two Higgs doublet model}",
    eprint = "1708.06176",
    archivePrefix = "arXiv",
    primaryClass = "hep-ph",
    doi = "10.1016/j.nuclphysb.2017.10.014",
    journal = "Nucl. Phys. B",
    volume = "925",
    pages = "560--606",
    year = "2017"
}

@article{Abdullah:2018ets,
    author = "Abdullah, Mohammad and Calle, Julian and Dutta, Bhaskar and Fl\'orez, Andr\'es and Restrepo, Diego",
    title = "{Probing a simplified, $W^{\prime}$ model of $R(D^{(\ast)})$ anomalies using $b$-tags, $\tau$ leptons and missing energy}",
    eprint = "1805.01869",
    archivePrefix = "arXiv",
    primaryClass = "hep-ph",
    reportNumber = "MI-TH-1881",
    doi = "10.1103/PhysRevD.98.055016",
    journal = "Phys. Rev. D",
    volume = "98",
    number = "5",
    pages = "055016",
    year = "2018"
}

@article{Iguro:2018fni,
    author = "Iguro, Syuhei and Omura, Yuji and Takeuchi, Michihisa",
    title = "{Test of the $R(D^{(*)})$ anomaly at the LHC}",
    eprint = "1810.05843",
    archivePrefix = "arXiv",
    primaryClass = "hep-ph",
    reportNumber = "IPMU18-0171",
    doi = "10.1103/PhysRevD.99.075013",
    journal = "Phys. Rev. D",
    volume = "99",
    number = "7",
    pages = "075013",
    year = "2019"
}

@article{Baker:2019sli,
    author = {Baker, Michael J. and Fuentes-Mart\'\i{}n, Javier and Isidori, Gino and K\"onig, Matthias},
    title = "{High- $p_T$ signatures in vector\textendash{}leptoquark models}",
    eprint = "1901.10480",
    archivePrefix = "arXiv",
    primaryClass = "hep-ph",
    reportNumber = "ZU-TH-19/05",
    doi = "10.1140/epjc/s10052-019-6853-x",
    journal = "Eur. Phys. J. C",
    volume = "79",
    number = "4",
    pages = "334",
    year = "2019"
}

@article{Marzocca:2020ueu,
    author = "Marzocca, David and Min, Ui and Son, Minho",
    title = "{Bottom-Flavored Mono-Tau Tails at the LHC}",
    eprint = "2008.07541",
    archivePrefix = "arXiv",
    primaryClass = "hep-ph",
    doi = "10.1007/JHEP12(2020)035",
    journal = "JHEP",
    volume = "12",
    pages = "035",
    year = "2020"
}

@article{Iguro:2020keo,
    author = "Iguro, Syuhei and Takeuchi, Michihisa and Watanabe, Ryoutaro",
    title = "{Testing leptoquark/EFT in ${\bar{B}} \rightarrow {D^{(*)}}l{\bar{\nu }}$ at the LHC}",
    eprint = "2011.02486",
    archivePrefix = "arXiv",
    primaryClass = "hep-ph",
    doi = "10.1140/epjc/s10052-021-09125-5",
    journal = "Eur. Phys. J. C",
    volume = "81",
    number = "5",
    pages = "406",
    year = "2021"
}

@article{Buchmuller:1986zs,
    author = "Buchmuller, W. and Ruckl, R. and Wyler, D.",
    title = "{Leptoquarks in Lepton - Quark Collisions}",
    reportNumber = "DESY-86-150, ITP-UH-14-86",
    doi = "10.1016/0370-2693(87)90637-X",
    journal = "Phys. Lett. B",
    volume = "191",
    pages = "442--448",
    year = "1987",
    note = "[Erratum: Phys.Lett.B 448, 320--320 (1999)]"
}

@article{Alwall:2014hca,
    author = "Alwall, J. and Frederix, R. and Frixione, S. and Hirschi, V. and Maltoni, F. and Mattelaer, O. and Shao, H. -S. and Stelzer, T. and Torrielli, P. and Zaro, M.",
    title = "{The automated computation of tree-level and next-to-leading order differential cross sections, and their matching to parton shower simulations}",
    eprint = "1405.0301",
    archivePrefix = "arXiv",
    primaryClass = "hep-ph",
    reportNumber = "CERN-PH-TH-2014-064, CP3-14-18, LPN14-066, MCNET-14-09, ZU-TH-14-14",
    doi = "10.1007/JHEP07(2014)079",
    journal = "JHEP",
    volume = "07",
    pages = "079",
    year = "2014"
}

@article{Ball:2012cx,
    author = "Ball, Richard D. and others",
    title = "{Parton distributions with LHC data}",
    eprint = "1207.1303",
    archivePrefix = "arXiv",
    primaryClass = "hep-ph",
    reportNumber = "EDINBURGH-2012-08, IFUM-FT-997, FR-PHENO-2012-014, RWTH-TTK-12-25, CERN-PH-TH-2012-037, SFB-CPP-12-47",
    doi = "10.1016/j.nuclphysb.2012.10.003",
    journal = "Nucl. Phys. B",
    volume = "867",
    pages = "244--289",
    year = "2013"
}

@article{Bierlich:2022pfr,
    author = "Bierlich, Christian and others",
    title = "{A comprehensive guide to the physics and usage of PYTHIA 8.3}",
    eprint = "2203.11601",
    archivePrefix = "arXiv",
    primaryClass = "hep-ph",
    reportNumber = "LU-TP 22-16, MCNET-22-04, FERMILAB-PUB-22-227-SCD",
    doi = "10.21468/SciPostPhysCodeb.8",
    journal = "SciPost Phys. Codeb.",
    volume = "2022",
    pages = "8",
    year = "2022"
}

@article{deFavereau:2013fsa,
    author = "de Favereau, J. and Delaere, C. and Demin, P. and Giammanco, A. and Lema\^\i{}tre, V. and Mertens, A. and Selvaggi, M.",
    collaboration = "DELPHES 3",
    title = "{DELPHES 3, A modular framework for fast simulation of a generic collider experiment}",
    eprint = "1307.6346",
    archivePrefix = "arXiv",
    primaryClass = "hep-ex",
    doi = "10.1007/JHEP02(2014)057",
    journal = "JHEP",
    volume = "02",
    pages = "057",
    year = "2014"
}

@article{Alonso:2013hga,
    author = "Alonso, Rodrigo and Jenkins, Elizabeth E. and Manohar, Aneesh V. and Trott, Michael",
    title = "{Renormalization Group Evolution of the Standard Model Dimension Six Operators III: Gauge Coupling Dependence and Phenomenology}",
    eprint = "1312.2014",
    archivePrefix = "arXiv",
    primaryClass = "hep-ph",
    reportNumber = "CERN-PH-TH-2013-305, CERN-PH-TH/2013-305",
    doi = "10.1007/JHEP04(2014)159",
    journal = "JHEP",
    volume = "04",
    pages = "159",
    year = "2014"
}

@article{Gonzalez-Alonso:2017iyc,
    author = "Gonz\'alez-Alonso, Mart\'\i{}n and Martin Camalich, Jorge and Mimouni, Kin",
    title = "{Renormalization-group evolution of new physics contributions to (semi)leptonic meson decays}",
    eprint = "1706.00410",
    archivePrefix = "arXiv",
    primaryClass = "hep-ph",
    reportNumber = "CERN-TH-2017-103",
    doi = "10.1016/j.physletb.2017.07.003",
    journal = "Phys. Lett. B",
    volume = "772",
    pages = "777--785",
    year = "2017"
}

@article{Fuentes-Martin:2020lea,
    author = "Fuentes-Martin, Javier and Greljo, Admir and Martin Camalich, Jorge and Ruiz-Alvarez, Jos\'e David",
    title = "{Charm physics confronts high-p$_{T}$ lepton tails}",
    eprint = "2003.12421",
    archivePrefix = "arXiv",
    primaryClass = "hep-ph",
    reportNumber = "CERN-TH-2020-047, ZU-TH 07/20",
    doi = "10.1007/JHEP11(2020)080",
    journal = "JHEP",
    volume = "11",
    pages = "080",
    year = "2020"
}

@article{Bordone:2026gqs,
    author = {Bordone, Marzia and Heald, Ollie and J{\"u}ttner, Andreas},
    title = "{Angular Analysis of $B \to D^{*}\ell \bar\nu_{\ell}$ from Lattice and Experiment: $|V_{cb}|$ and New Physics Constraints}",
    eprint = "2606.23410",
    archivePrefix = "arXiv",
    primaryClass = "hep-ph",
    reportNumber = "CERN-TH-2026-126, MITP-26-026",
    month = "6",
    year = "2026"
}

@article{Bhattiprolu:2020mwi,
    author = "Bhattiprolu, Prudhvi N. and Martin, Stephen P. and Wells, James D.",
    title = "{Criteria for projected discovery and exclusion sensitivities of counting experiments}",
    eprint = "2009.07249",
    archivePrefix = "arXiv",
    primaryClass = "physics.data-an",
    doi = "10.1140/epjc/s10052-020-08819-6",
    journal = "Eur. Phys. J. C",
    volume = "81",
    number = "2",
    pages = "123",
    year = "2021"
}

@article{ATLAS:2019lsy,
    author = "Aad, Georges and others",
    collaboration = "ATLAS",
    title = "{Search for a heavy charged boson in events with a charged lepton and missing transverse momentum from $pp$ collisions at $\sqrt{s} = 13$ TeV with the ATLAS detector}",
    eprint = "1906.05609",
    archivePrefix = "arXiv",
    primaryClass = "hep-ex",
    reportNumber = "CERN-EP-2019-100",
    doi = "10.1103/PhysRevD.100.052013",
    journal = "Phys. Rev. D",
    volume = "100",
    number = "5",
    pages = "052013",
    year = "2019"
}

@article{Ray:2023xjn,
    author = "Ray, Ipsita and Nandi, Soumitra",
    title = "{Test of new physics effects in $ \overline{B}\to \left({D}^{\left(\ast \right)},\pi \right){\ell}^{-}{\overline{\nu}}_{\ell } $ decays with heavy and light leptons}",
    eprint = "2305.11855",
    archivePrefix = "arXiv",
    primaryClass = "hep-ph",
    doi = "10.1007/JHEP01(2024)022",
    journal = "JHEP",
    volume = "01",
    pages = "022",
    year = "2024"
}

@article{ATLAS:2024tnr,
    author = "Aad, Georges and others",
    collaboration = "ATLAS",
    title = "{Measurements of the production cross-section for a Z boson in association with b- or c-jets in proton{\textendash}proton collisions at $\sqrt{s} = 13$ TeV with the ATLAS detector}",
    eprint = "2403.15093",
    archivePrefix = "arXiv",
    primaryClass = "hep-ex",
    reportNumber = "CERN-EP-2024-081",
    doi = "10.1140/epjc/s10052-024-13159-w",
    journal = "Eur. Phys. J. C",
    volume = "84",
    number = "9",
    pages = "984",
    year = "2024"
}

@article{NNPDF:2021njg,
    author = "Ball, Richard D. and others",
    collaboration = "NNPDF",
    title = "{The path to proton structure at 1{\%} accuracy}",
    eprint = "2109.02653",
    archivePrefix = "arXiv",
    primaryClass = "hep-ph",
    reportNumber = "Edinburgh 2021/12, Nikhef-2021-013, TIF-UNIMI-2021-11",
    doi = "10.1140/epjc/s10052-022-10328-7",
    journal = "Eur. Phys. J. C",
    volume = "82",
    number = "5",
    pages = "428",
    year = "2022"
}
\end{document}